\documentclass[lettersize,journal]{IEEEtran}
\usepackage{amsmath,amssymb,bm}
\usepackage{booktabs,multirow}
\usepackage{graphicx}
\usepackage{algorithm}
\usepackage{algpseudocode}
\usepackage{cite}
\usepackage{color}
\usepackage{comment}
\usepackage{url}
\usepackage{adjustbox}
\usepackage{hyperref}
\allowdisplaybreaks[3]

\newcommand{\figplaceholder}[2][44mm]{%
\IfFileExists{#2}{\includegraphics[width=\linewidth]{#2}}{%
\fbox{\parbox[c][#1][c]{0.94\linewidth}{\centering
\textbf{Reserved figure panel}\\[1mm]
\texttt{\detokenize{#2}}}}}}

\allowdisplaybreaks[3]

\begin{document}
\bstctlcite{IEEEreferencecontrol}

\title{Heterogeneous GNN-Enabled QoS-Aware Transmit Design for Cognitive Satellite-Terrestrial Networks}
\author{Ruiyang Xiang, Yang Lu~\IEEEmembership{Senior Member,~IEEE}, Wei Chen,~\IEEEmembership{Senior Member,~IEEE}, Zhiguo Ding,~\IEEEmembership{Fellow,~IEEE}
\thanks{Ruiyang Xiang and Yang Lu are with the State Key Laboratory of Advanced Rail Autonomous Operation, and also with the School of Computer Science and Technology, Beijing Jiaotong University, Beijing 100044, China (e-mail: 25120368@bjtu.edu.cn, yanglu@bjtu.edu.cn).}
\thanks{Wei Chen is with the School of Electronics and Information Engineering, Beijing Jiaotong University, Beijing 100044, China (e-mail: weich@bjtu.edu.cn).}
\thanks{Zhiguo Ding is with the School of Electrical and Electronic Engineering (EEE), Nanyang Technological University, Singapore 639798 (Zhiguo.ding@ntu.edu.sg).}
}

\maketitle
\begin{abstract}
This paper investigates beamforming design for the quality of service (QoS)-constrained sum rate maximization problem in cognitive satellite–terrestrial networks (CSTNs). To achieve a better tradeoff between system performance and computational latency, we propose a graph neural network (GNN)-based framework, termed CRNet, to tackle this problem. We construct a heterogeneous graph to characterize the heterogeneity of primary users (PUs) and secondary users (SUs), as well as their intra- and inter-system interference. CRNet leverages node- and edge-aware TransformerConv to learn graph-aware user representations and integrates a structured beamforming generation module for efficient beamforming learning. An adaptive penalty-based unsupervised training strategy balances the sum rate and QoS violations, while a lightweight inference QoS-aware refinement mechanism recomputes power allocation to enhance QoS guarantees. Extensive experiments across four CSTN scenarios compare CRNet with conventional regularized zero-forcing (RZF) and successive convex approximation (SCA) schemes in terms of sum rate, QoS feasibility, and inference speed. Seven ablation studies verify the efficacy of core modules, and additional results demonstrate the strong scalability of CRNet under diverse network conditions.
\end{abstract}



\section{Introduction}
Integrated satellite–terrestrial networks extend wireless coverage by complementing terrestrial cellular systems with wide-area satellite connectivity \cite{fontanesi2026ai}. Given terrestrial spectrum scarcity and the underutilization of satellite spectral resources, cognitive radio (CR) serves as a vital technique to enable dynamic spectrum sharing. In cognitive satellite–terrestrial networks (CSTNs), terrestrial secondary users (SUs) can opportunistically reuse the licensed spectrum of satellite primary users (PUs) while maintaining PU quality of service (QoS). However, cross-system coexistence introduces strong interference coupling between satellite and terrestrial subsystems \cite{lin2018joint}, which necessitates joint beamforming to suppress both intra- and cross-system interference.
The resulting beamforming problem is inherently nonconvex, since the signal and interference power of each user are tightly coupled across all primary and secondary beamformers. Classical optimization methods provide feasible solutions for such nonconvex problems. Specifically, weighted minimum mean-square error (WMMSE) iteratively optimizes sum-utility maximization \cite{shi2011iteratively}, while successive convex approximation (SCA) offers a general framework \cite{scutari2017sca} for constrained nonconvex beamforming under explicit QoS requirements \cite{zhang2020multicast}. Although these methods yield reliable numerical solutions, they require iterative recomputation for each channel realization, leading to substantial online computational overhead. This fundamental performance–latency tradeoff motivates deep learning (DL)-based beamforming approaches, which shift heavy computation to offline training and enable low-latency online inference.

DL has emerged as a compelling alternative that maps channel state information (CSI) to optimal transmit designs \cite{xia2020deep}. Given the importance of tailoring network architectures to system characteristics, graph neural networks (GNNs) offer a natural paradigm for modeling wireless systems by representing communication entities as nodes and interference couplings as edges \cite{eisen2020optimal}. Through message passing, GNNs can capture latent interactions among wireless entities to facilitate downstream tasks. Furthermore, permutation equivariance and parameter sharing empower generalization across varying system sizes, enhancing the practical implementability of GNNs \cite{shen2021graph}. These GNN merits are particularly suitable for CSTN scenarios. However, parameter sharing across heterogeneous PUs and SUs, as well as diverse directed interference relations, limits model representation capacity. Therefore, a type- and relation-aware graph representation is required to capture CSTN heterogeneity for precise interference modeling.

Well-designed GNN-aided beamforming frameworks inherently support fast and scalable inference. Therefore, the core challenges lie in objective performance improvement and QoS guarantee. In particular, the latter is more critical yet challenging for CSTNs, since QoS guarantee underpins spectrum reuse. Compared with power allocation problems that yield real-valued scalar outputs, beamforming design poses greater challenges owing to its complex-valued vector outputs. To enhance model expressiveness, existing DL methods embed optimization priors to generate structured beamforming, mainly relying on real-valued scalar learning to model beam directions and transmit power \cite{xia2020model}. For instance, He \emph{et al.} used GNNs to learn transmit powers and mixing coefficients for maximum ratio transmission and zero-forcing (ZF) directions, thereby generating beamforming vectors from real-valued scalars in
interference channels \cite{he2025icgnn}. Structured beamforming designs simplify the optimization of beamforming vectors at the cost of sacrificing theoretically achievable performance. Therefore, output strategy design has attracted increasing attention for DL-enabled beamforming. Regarding QoS guarantee, most existing works adopt penalty methods to penalize QoS violations during the training phase. For instance, Li \emph{et al.} used either a fixed
penalty coefficient or adaptively updated Lagrange multipliers
to train a GNN for QoS-constrained sum-rate maximization
\cite{li2024crgat}. Nevertheless, penalty weights are highly dependent on training scenarios, and these methods lack proactive adjustment to handle QoS violations during implementation.

This paper proposes a novel GNN-based framework for QoS-constrained beamforming design in CSTNs.   The main contributions of this work are summarized as follows:
\begin{itemize}
    \item We model a CSTN system where multiple satellite PUs and terrestrial SUs coexist and share the same spectrum resource. For this system, we formulate a sum-rate maximization problem under the QoS constraints of both PUs and SUs, which requires the joint optimization of beamforming vectors for the satellite and the terrestrial base station (BS). To effectively capture heterogeneous user characteristics and complex interference interactions, we further model the entire CSTN as a heterogeneous graph. The constructed graph contains two node types corresponding to PUs and SUs and four edge relations to describe diverse interference links. Specifically, node features are built from user types and CSI vectors, while manually defined edge features quantify the inter-node interference level based on the regularized ZF (RZF) reference beamforming \cite{nguyen2019multi} scheme.

    \item To tackle the above optimization problem on the constructed heterogeneous graph, we propose a GNN-based framework termed CRNet. In terms of network architecture, CRNet first utilizes a shared encoder to extract unified feature representations for both PUs and SUs. Then, node- and edge-aware TransformerConv layers are adopted to iteratively update node embeddings, fully capturing the topological correlations and interference interactions among heterogeneous users. The learned node representations are input into a dedicated structured beamforming generation module, which adopts four node-aware networks for different user types to independently learn the power and direction components of beamforming vectors.
    
   \item To guarantee system QoS performance, we integrate QoS-aware unsupervised training with a dedicated inference-stage power refinement strategy. During training, adaptive penalty coefficients are adopted to balance the sum rate and mitigate QoS violations of both PUs and SUs. Outside the backpropagation optimization loop, the proposed QoS-aware refinement mechanism recomputes power allocation based on the well-learned beamforming directions by solving QoS equivalence equations. The recomputed power allocation is treated as an alternative candidate solution, which is selected only if it improves the solution feasibility and/or sum rate.
   
\end{itemize}

Extensive numerical experiments are conducted to validate the proposed CRNet under four CSTN scenarios. We comprehensively evaluate the feasibility rate, achievable sum rate, and inference time of CRNet, RZF, and SCA. The results demonstrate that CRNet effectively achieves a better tradeoff between system performance and computational latency. Furthermore, we carry out seven ablation experiments to verify the effectiveness of the manually defined edge features, network architecture, loss function, and QoS-aware refinement module. Additional results confirm the good scalability of CRNet for varying numbers of PUs and SUs. 


\section{Related Works}

\subsection{GNN-Enabled Transmit Design}
\label{subsec:related_gnn}

GNNs leverage wireless network topology and parameter sharing to enable scalable optimization. Eisen and Ribeiro proposed a random edge GNN (REGNN) for resource allocation over fading interference graphs \cite{eisen2020optimal}, while Shen \emph{et al.} investigated message-passing GNNs for scalable power control and beamforming \cite{shen2021graph}. Chowdhury \emph{et al.} combined GNNs with unfolded WMMSE iterations for sum-rate maximization in multi-antenna interference networks \cite{chowdhury2024deep}. Wang \emph{et al.} introduced edge-update message passing for cooperative beamforming \cite{wang2023edgegnn}, and Gu \emph{et al.} developed distributed GNNs for joint beamforming and power control in massive ultra-reliable low-latency communication networks \cite{gu2024distributed}. For multi-user multiple-input single-output (MU-MISO) beamforming, Li \emph{et al.} put forward a complex residual graph attention network (GAT) to maximize the sum rate under individual rate constraints \cite{li2024crgat}, alongside a complex edge graph attention network for max–min fair beamforming \cite{li2024gnn}. These works characterize graph representations to capture interference and support scalable resource allocation and beamforming. Nevertheless, such formulations do not categorize users into distinct node types.

Heterogeneous GNNs further differentiate diverse entity and relation types within wireless systems. Zhao \emph{et al.} systematically explored heterogeneous graph construction and type-dependent parameter sharing for wireless policies with desirable permutation properties \cite{zhao2025heterogeneous}. Huang \emph{et al.} modeled BSs and user equipment as distinct node types, and desired and interfering links as separate edge types, for sub-6GHz-assisted millimeter-wave (mmWave) hybrid beamforming \cite{huang2024sub6ghz}. Mehrabian and Wong proposed a metapath-based heterogeneous graph Transformer for reconfigurable intelligent surface (RIS)-aided multi-user multiple-input multiple-output (MIMO) terahertz systems, to jointly optimize precoding, RIS phase shifts, and adaptive sub-band bandwidth allocation subject to QoS constraints \cite{mehrabian2024joint}. Li \emph{et al.} examined homogeneous and heterogeneous graph representations for mmWave hybrid beamforming and constructed GAT and heterogeneous graph attention network (HGAT) architectures for power allocation, radio-frequency precoding, and baseband precoding \cite{li2025heterogeneous}. Heterogeneous graph learning has also been deployed for joint RIS association and beamforming in multi-RIS mmWave systems \cite{liu2025multiris}, active/passive beamforming in distributed simultaneously transmitting and reflecting RIS (STAR-RIS) systems \cite{le2025starris}, and energy-efficient joint beamforming and RIS phase optimization \cite{yin2026risgnn}. For cooperative satellite--terrestrial cell-free massive MIMO systems, Van Chien \emph{et al.} developed a heterogeneous GNN with satellite, access-point, and user node types for unsupervised uplink power allocation and user scheduling from statistical CSI \cite{vanchien2024joint}. These studies verify the efficacy of type-aware graph learning for heterogeneous wireless systems, whose node and edge types are tailored for terrestrial communication architectures such as RIS-assisted and hybrid-beamforming systems, as well as cooperative satellite-terrestrial systems.

Regarding the two types of users in CSTN, namely PUs and SUs, heterogeneous modeling and GNN-based frameworks are better suited for developing GNN-enabled transmit design.

\subsection{QoS-Aware Transmit Learning}
\label{subsec:related_qos}
Most existing works have demonstrated that DL models can act as efficient solvers for unconstrained or simply constrained transmit design, e.g., under only power budget constraints. However, it remains challenging for DL models to guarantee QoS requirements. Three main approaches have been developed for this purpose: structured beamforming generation, penalty-based training, and inference-stage refinement.

Structured beamforming generation implicitly improves QoS guarantees owing to problem simplification. Xia \emph{et al.} leveraged uplink–downlink duality and optimal beamforming structures to design neural networks for signal-to-interference-plus-noise ratio (SINR) balancing, power minimization, and sum-rate maximization \cite{xia2020deep}. Zhang \emph{et al.} learned low-dimensional power parameters from uplink CSI to reconstruct downlink beamformers \cite{zhang2022model}. Jin \emph{et al.} embedded WMMSE- and power-iteration-inspired operations into a model-driven network for RIS-assisted MU-MISO beamforming \cite{jin2024lowcomplexity}. Liang \emph{et al.} adopted a GNN to parameterize robust beamforming under channel uncertainty and probabilistic rate constraints \cite{liang2024data}. These approaches ease the learning burden by incorporating analytical or optimization structures within beamforming generation. 

Penalty-based training mainly employs fixed or adaptive penalty weights to balance the objective minimization and QoS violations. Chen \emph{et al.} handled QoS constraints in unsupervised cell-free beamforming with a dedicated network that reduces the loss hyperparameters, and introduced a learnable safety distance into the loss to lower the QoS violation rate \cite{chen2023qos}. Li \emph{et al.} proposed an augmented-Lagrangian penalty-dual framework, which alternately optimizes beamformer-prediction and multiplier-estimation networks \cite{li2024penaltydual}. In CSTNs, Zhai \emph{et al.} used multi-agent deep Q-learning to allocate terrestrial BS antenna powers for throughput improvement, with negative rewards for violations of the interference limit protecting satellite PUs \cite{zhai2025power}. Nevertheless, penalty-only strategies cannot guarantee feasible solutions during inference. 

Furthermore, inference-stage refinement leverages differentiable projection or iterative updating to embed explicit constraint enforcement. Alizadeh and Tabassum devised implicit and explicit differentiable projections for QoS-constrained power control via convex optimization layers and iterative correction, respectively \cite{alizadeh2023power}. Alizadeh \emph{et al.} presented piecewise differentiable projection for joint beamforming and phase-shift optimization in STAR-RIS networks subject to minimum-rate constraints \cite{alizadeh2024qos}. Zhao \emph{et al.} coupled a GNN with implicit projection to enforce feasibility for integrated sensing and communication (ISAC) beamforming \cite{zhao2025learning}. Huang \emph{et al.} developed feasibility-guided beamforming for cell-free ISAC, where a heterogeneous GNN provides initialization, followed by end-to-end trained optimization-inspired refinement layers \cite{huang2026feasibility}.

These three categories of QoS-aware approaches have all been validated as effective, yet few existing works jointly exploit their complementary advantages.

\section{System Model and Physical Channel}
\label{sec:system}

Consider a CSTN in which a gateway coordinates a satellite primary system and a terrestrial secondary system that share an mmWave frequency band under a CR framework. Specifically, the satellite system consists of a geostationary Earth orbit (GEO) satellite that employs a multi-feed reflector antenna to generate $N_{\rm P}$ spot beams for serving $M$ terrestrial PUs, while the terrestrial system comprises an $N_{\rm S}$-antenna BS serving $N$ SUs. Let $\mathcal M$ and $\mathcal N$ denote the PU and SU index sets, respectively.

\subsection{Channel Model}

For PU/SU $i$, the channel vectors from the satellite and the BS are defined as $\bm f_i\in\mathbb C^{N_{\rm P}}$ and $\bm h_i\in\mathbb C^{N_{\rm S}}$, which are detailed as follows \cite{lin2018joint}.

\subsubsection{Satellite Channel Model}
The satellite–terrestrial channel vector $\bm{f}_i$ from the GEO satellite to user $i$ consists of three dominant components: free-space path loss, rain attenuation fading, and satellite antenna beam gain. The composite channel vector is formulated as \cite{zheng2012physical}
\begin{flalign}
\bm{f}_i
= \underbrace{\frac{c}{4\pi f_c \sqrt{H_{\rm GEO}^2 + d_i^2}}}_{\text{Path loss}}
\cdot
\underbrace{\xi_i^{-\frac{1}{2}} e^{-{\rm j}\bm{p}_i}}_{\text{Rain attenuation}}
\odot
\underbrace{\bm{b}_i^{\frac{1}{2}}}_{\text{Beam gain}},
\label{eq:sat_channel}
\end{flalign}
where $\odot$ denotes the Hadamard product. The parameters in \eqref{eq:sat_channel} are defined as follows: $c$ is the speed of light, $f_c$ denotes the carrier frequency, $H_{\rm GEO}$ represents the altitude of the GEO satellite, and $d_i$ is the horizontal distance from user $i$ to the beam center within satellite coverage. In addition, $\xi_i$ denotes the power attenuation coefficient induced by rainfall, and $\bm{p}_i\in\mathbb{C}^{N_{\rm P}}$ is the corresponding phase fading vector. The term $\bm{b}_i^{1/2}$ denotes the element-wise square root of the satellite beam gain vector, whose $n$-th entry is given by
\begin{flalign}
\left[\bm{b}_i\right]_n
= b_{\max}
\left(
\frac{J_1(a_{n,i})}{2a_{n,i}}
+ 36\frac{J_3(a_{n,i})}{a_{n,i}^{3}}
\right)^2,
\label{eq:beam_gain}
\end{flalign}
where $b_{\max}$ is the maximum antenna gain of the satellite feed, and the intermediate variable $a_{n,i}$ is calculated as
\begin{flalign}
a_{n,i}
= 2.07123 \cdot \frac{\sin\varphi_{n,i}}{\sin\varphi_{3\mathrm{dB}}}.
\label{eq:beam_argument}
\end{flalign}
Here, $\varphi_{n,i}$ is the off-boresight angle between the satellite-to-user direction and the boresight of the $n$-th satellite feed, and $\varphi_{3\mathrm{dB}}$ stands for the 3-dB beamwidth of the satellite antenna. $J_1(\cdot)$ and $J_3(\cdot)$ represent the first-kind Bessel functions with orders of 1 and 3, respectively.

\subsubsection{Terrestrial Channel Model}
The terrestrial BS deploys an $N_{\rm S}=N_1\times N_2$ uniform planar array (UPA) with half-wavelength antenna spacing. The outdoor mmWave channel vector from the BS to user $i$ is expressed as \cite{lin2018robust}
\begin{flalign}
    {\bf h}_i =&\sqrt{g_{u_0,\nu_0}}\rho_{0,i}{\rm Vec}\left({\bm A_{u_0,\nu_0}}\right)\label{eq:terr_channel}\\
    &+\frac{1}{\sqrt P}\sum\nolimits_{p=1}^{P}
 \sqrt{g_{u_p,\nu_p}}\rho_{p,i}{\rm Vec}\left(\bm A_{u_p,\nu_p}\right), \nonumber
\end{flalign}
where $g_{u_p,\nu_p}$, $\rho_{p,i}$, and $\bm A_{u_p,\nu_p}$ ($p\in\{0,1,\ldots,P\}$) denote the array element gain, complex path gain, and array steering matrix for the $p$-th multipath component, respectively. Specifically, $g_{u_p,\nu_p}$ and $\bm A_{u_p,\nu_p}$ depend on the azimuth angle $u_p$ and elevation angle $\nu_p$, and $P$ is the total number of multipath components. 

\subsection{Problem Formulation}

Let $\bm w_m \in {\mathbb C}^{N_{\rm P}}$ and $\bm v_n \in {\mathbb C}^{N_{\rm S}}$  denote the beamforming vectors of the satellite and the BS, respectively. To  characterize the intra-system interference for PU $m$ and SU $n$ and inter-system interference for PU $m$ and SU $n$, we define
\begin{flalign}
I_{{\rm P},m}^{\rm Intra}\left(\left\{\bm w_{m^{\prime}}\right\}_{{m^{\prime}}\ne m} \right)
&=\sum\nolimits_{m^{\prime}\in{\cal M}\setminus\{m\}}
  \left|\bm f_{m}^H\bm w_{m^{\prime}}\right|^2,\\
  I_{{\rm S},n}^{\rm Intra}\left(\left\{\bm v_{n^{\prime}}\right\}_{{n^{\prime}}\ne n} \right)
&=\sum\nolimits_{n^{\prime}\in{\cal N}\setminus\{n\}}
  \left|\bm h_{n}^H\bm v_{n^{\prime}}\right|^2,\\
  I_{{\rm P},m}^{\rm Inter}\left(\left\{\bm v_{n}\right\} \right)
&=\sum\nolimits_{n\in{\cal N}}\left|\bm h_{m}^H\bm v_n\right|^2,\\
I_{{\rm S},n}^{\rm Inter}\left(\left\{\bm w_{m}\right\} \right)
&=\sum\nolimits_{m\in{\cal M}}\left|\bm f_n^H\bm w_m\right|^2.
\end{flalign}
The corresponding achievable rates for  PU  $m$ and SU $n$ are respectively given by
\begin{flalign}
&R_{{\rm P},m}\left(\left\{{\bm w}_m,{\bm v}_n\right\} \right)\\
&=\log_2\left(1+\frac{|\bm f_{m}^H\bm w_m|^2}
{I_{{\rm P},m}^{\rm Intra}\left(\left\{\bm w_{m^{\prime}}\right\}_{{m^{\prime}}\ne m} \right)+I_{{\rm P},m}^{\rm Inter}\left(\left\{\bm v_{n}\right\} \right)+\sigma^2}\right),\nonumber\\
&R_{{\rm S},n}\left(\left\{{\bm w}_m,{\bm v}_n\right\} \right)
\\
&=\log_2\left(1+\frac{|\bm h_n^H\bm v_n|^2}
{I_{{\rm S},n}^{\rm Intra}\left(\left\{\bm v_{n^{\prime}}\right\}_{{n^{\prime}}\ne n} \right)+I_{{\rm S},n}^{\rm Inter}\left(\left\{\bm w_{m}\right\} \right)+\sigma^2}\right),\nonumber
\end{flalign}
where $\sigma^2$  denotes the  power of additive white Gaussian noise.

Our objective is to maximize the system sum rate of the PUs and SUs while satisfying the QoS requirements of all users and the transmit power constraints at the satellite  and BS. Mathematically, the considered beamforming optimization problem is formulated as
\begin{subequations}\label{prob:main}
\begin{align}
\max_{\{{\bm w}_m,{\bm v}_n\}}~&
\sum_{m\in\cal M}  R_{{\rm P},m}\left(\left\{{\bm w}_m,{\bm v}_n\right\} \right)+ \sum_{n\in\cal N} R_{{\rm S},n}\left(\left\{{\bm w}_m,{\bm v}_n\right\} \right)\nonumber\\
{\rm s.t.}~
&R_{{\rm P},m}\left(\left\{{\bm w}_m,{\bm v}_n\right\} \right)\ge r_{\rm P},~ \forall m,\label{eq:rate:1}\\
&R_{{\rm S},n}\left(\left\{{\bm w}_m,{\bm v}_n\right\} \right)\ge r_{\rm S},~ \forall n,\label{eq:rate:2}\\
&\sum\nolimits_{m\in\cal M}  \left\|{\bm w}_m \right\|^2\le P_{\rm P},\label{eq:power:1}\\
&\sum\nolimits_{n\in\cal N} \left\|\bm v_n\right\|^2\le P_{\rm S},\label{eq:power:2}
\end{align}
\end{subequations}
where  $P_{\rm P}$ and $P_{\rm S}$ denote the power budgets at the satellite and the BS, respectively.


\section{Graph Representation for Cognitive Satellite-Terrestrial Networks}
\label{sec:graph}
\begin{figure}
    \centering
    \includegraphics[width=0.6\linewidth]{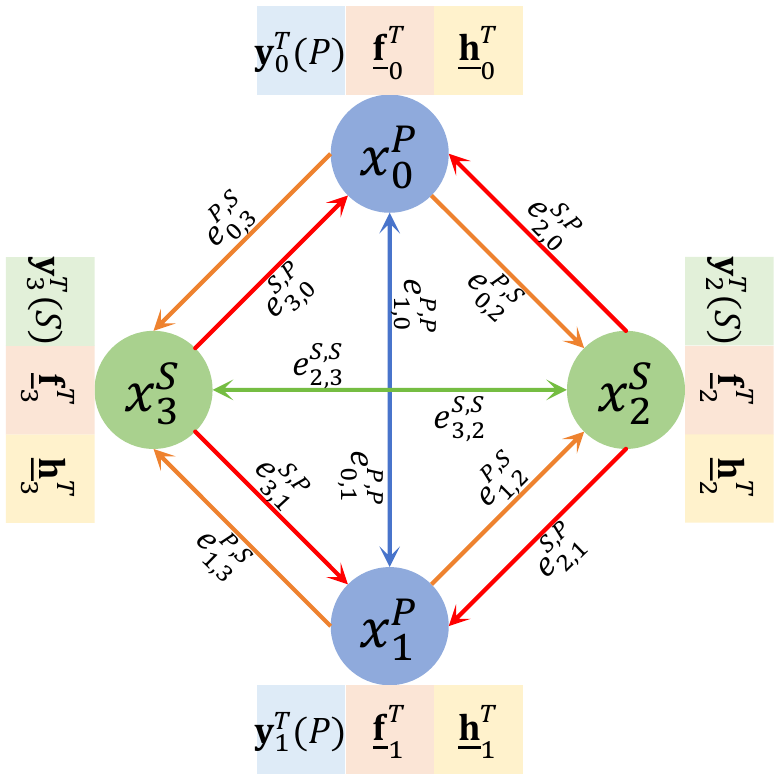}
    \caption{Graph representation of the considered CSTN.}
    \label{fig:placeholder}
    \vspace{-0.5 cm}
\end{figure}

The system is modeled as a loop-free complete directed graph. Given a specific channel realization, the graph structure is characterized as
\begin{equation}
\begin{aligned}
\mathcal{G}=\big(&\mathcal{V},\mathcal{E},\mathcal{A},\mathcal{R},\mathbf{1}_{K}-\mathbf{I}_{K}\big),
\end{aligned}
\label{eq:graph}
\end{equation}
where $\mathcal{V}$, $\mathcal{E}$, $\mathcal{A}$, and $\mathcal{R}$ are the node set, directed edge set, node type set, and relation set, respectively. Here, $(\mathbf{1}_{K}-\mathbf{I}_{K})$ denotes the adjacency matrix.

\begin{figure*}[t]
\centering
 \includegraphics[width=0.9\linewidth]{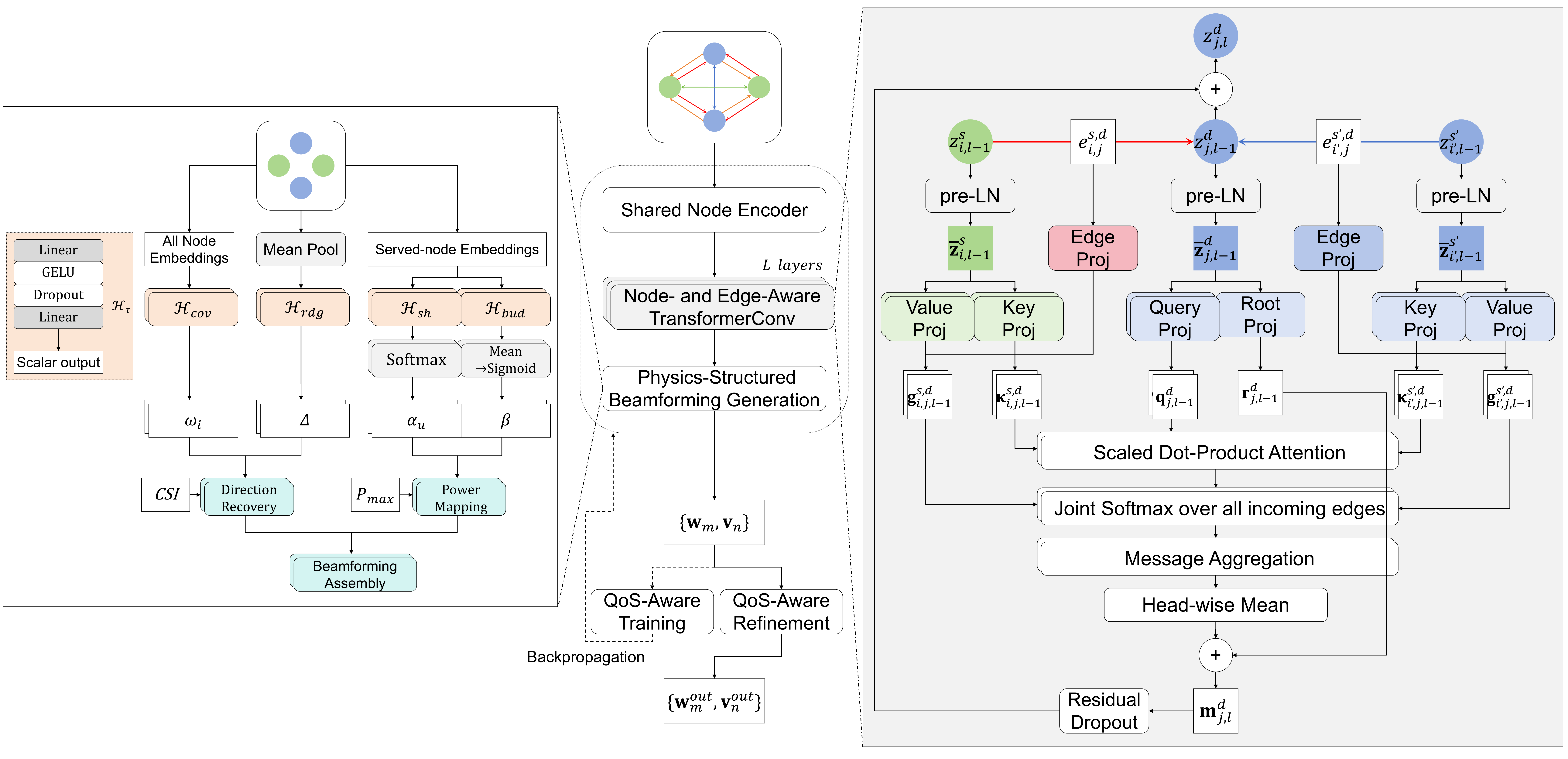}
\caption{Illustration of network architecture of CRNet.}
\label{fig:method-overview}
\vspace{-0.5 cm}
\end{figure*}

\subsection{Nodes and Node Features}
\label{subsec:user_graph}
\label{subsec:topology}

The node set contains two categories of nodes, namely $\mathcal{A}=\{\mathtt{P}, \mathtt{S}\}$, where $\mathtt{P}$ and $\mathtt{S}$ represent the PU-related and SU-related node types, respectively. Let $\mathcal{P}$ and $\mathcal{S}$  denote the PU and SU node subsets, respectively. Then,
\begin{equation}
\mathcal{V}=\mathcal{P}\cup\mathcal{S},~ |\mathcal{V}|=K\triangleq N+M.
\label{eq:graph-nodes}
\end{equation}

Four types of relations are defined based on the types of source and destination nodes, and $\cal R$ is given by
\begin{equation}
\begin{aligned}
\mathcal R=\big\{&\langle{\mathtt P},{\mathtt S}\rangle,
                 \langle{\mathtt S},{\mathtt P}\rangle,\langle{\mathtt P},{\mathtt P}\rangle,
                 \langle{\mathtt S},{\mathtt S}\rangle\big\}.
\end{aligned}
\label{eq:graph-relations}
\end{equation}
Here, the first two relations characterize cross-system interference, while the other two correspond to intra-system interference.

For a node $v_i^{\mathtt{s}}$, where the subscript and superscript denote the node index and node type, respectively, its node feature vector $\mathbf{x}_i^{\mathtt{s}}$ aggregates the one-hot user-type indicator and the real and imaginary components of all channel coefficients, formulated as
\begin{flalign}
    \bm x^{\mathtt s}_i&=\left[\bm y_i^T\left({\mathtt s}\right),\underline{\bm f}_i^T,\underline{\bm h}_i^T
                       \right]^T
                       \in\mathbb R^{2+2N_{\rm P}+2N_{\rm S}},
\end{flalign}
where 
\begin{flalign}
\bm y_i\left({\mathtt s}\right)&=\begin{cases}[0,1]^T,&{{\mathtt s}=\mathtt P},\\
[1,0]^T,&{{\mathtt s}=\mathtt S},\end{cases}\\
\underline{\bm f}_i&=\left[\Re\{\bm f_i\}^T,\Im\{\bm f_i\}^T\right]^T
                       \in\mathbb R^{2N_{\rm P}},\\
\underline{\bm h}_i&=\left[\Re\{\bm h_i\}^T,\Im\{\bm h_i\}^T\right]^T
                       \in\mathbb R^{2N_{\rm S}}.
\label{eq:node-representation}
\end{flalign}

\subsection{Edges and Edge Features}
\label{subsec:edge_features}
The overall edge set \(\mathcal{E}\) is split into four directed edge subsets. The subset collecting all directed relational edges corresponding to one relation is formally defined as
\begin{flalign}
    &\mathcal{E}^{\mathtt{s,d}}=\left\{e_{i,j}^{\mathtt{s,d}} = \left( v_{i}^{{\mathtt s}}, v_{j}^{{\mathtt d}} \right) \left| v_{i}^{{\mathtt s}}, v_{j}^{{\mathtt d}} \in \mathcal{V},~i\neq j,~\langle{\mathtt s},{\mathtt d}\rangle\in {\cal R}\right.\right\},\nonumber
\end{flalign}
where $e_{i,j}^{\mathtt{s},\mathtt{d}}$ denotes a directed edge starting from node $v_{i}^{\mathtt{s}}$ and ending at node $v_{j}^{\mathtt{d}}$. 

For a directed edge $e_{i,j}^{\mathtt{s},\mathtt{d}}$, the corresponding edge feature $\bm{e}_{i,j}^{\mathtt{s},\mathtt{d}}$ quantifies the interference level relative to the noise and desired signal power under RZF reference beamforming \cite{nguyen2019multi}, which is defined as
\begin{equation}
\bm{e}_{i,j}^{\mathtt{s},\mathtt{d}}=
\left[
\ln\left(\frac{L_{i,j}^{\mathtt{s},\mathtt{d}}}{\sigma^2}\right),
\ln\left(\frac{L_{i,j}^{\mathtt{s},\mathtt{d}}}{S_j^{\mathtt{d}}+\sigma^2}\right)
\right]^T\in\mathbb{R}^{2},
\label{eq:method-edge-feature}
\end{equation}
where the interference leakage power $L_{i,j}^{\mathtt{s},\mathtt{d}}$ and the desired signal power $S_j^{\mathtt{d}}$ are given by
\begin{flalign}
L^{\mathtt{s,d}}_{i, j}=\begin{cases}
 |\bm f_j^H\bm w_{i}^{\rm RZF}|^2,&\mathtt s=\mathtt P,\\
 |\bm h_j^H\bm v_i^{\rm RZF}|^2,&\mathtt s=\mathtt S,
 \end{cases}
S_j^{\mathtt d}=\begin{cases}
  |\bm f_j^H\bm w_{j}^{\rm RZF}|^2,&\mathtt d={\mathtt P},\\
 |\bm h_j^H\bm v_j^{\rm RZF}|^2,&\mathtt d={\mathtt S}.
 \end{cases}\nonumber
\end{flalign}
In particular, $\bm w_i^{\rm RZF}$ and $\bm v_i^{\rm RZF}$ denote the normalized RZF beamforming vectors for PU and SU, respectively, which are formulated as
\begin{flalign}
\bm w_i^{\rm RZF}
 &=
 \frac{\sqrt{\frac{P_{\rm P}}{M}}\left(\bm I_{N_{\rm P}}+\frac{P_{\rm P}}{M\sigma^2}
 \sum\nolimits_{k=1}^{K}\bm f_k\bm f_k^H\right)^{-1}\bm f_{i}}
 {\left\|\left(\bm I_{N_{\rm P}}+\frac{P_{\rm P}}{M\sigma^2}
 \sum\nolimits_{k=1}^{K}\bm f_k\bm f_k^H\right)^{-1}
 \bm f_{i}\right\|_2},
 \\
\bm v_i^{\rm RZF}
 &=
 \frac{\sqrt{\frac{P_{\rm S}}{N}}\left(\bm I_{N_{\rm S}}+\frac{P_{\rm S}}{N\sigma^2}
 \sum\nolimits_{k=1}^{K}\bm h_k\bm h_k^H\right)^{-1}\bm h_i}
 {\left\|\left(\bm I_{N_{\rm S}}+\frac{P_{\rm S}}{N\sigma^2}
 \sum\nolimits_{k=1}^{K}\bm h_k\bm h_k^H\right)^{-1}
 \bm h_i\right\|_2},
\label{eq:edge-rzf-reference}
\end{flalign}

\section{Network Architecture of CRNet}
\label{sec:graph_learning}

Our objective is to develop a GNN-based model that learns the mapping from the constructed graph $\cal G$ to the near-optimal solution ${\{{\bm w}^{\star}_m,{\bm v}^{\star}_n\}}$ to Problem \eqref{prob:main}. The resulting model, termed CRNet, comprises three core components: a shared node encoder, a node- and edge-aware TransformerConv module, and a beamforming generator. The network architecture of CRNet is detailed in the following.

\subsection{Shared Node Encoder}
\label{subsec:native_encoder}

The core objective of the shared node encoder is to generate the input feature for the first edge-aware TransformerConv layer, where the initialized feature of node $v_{i}^{\mathtt{s}}$ is denoted as $\bm z^{\tt s}_i{(0)}$.

Three independent projection layers map the three components of $\bm{x}_i^{\mathtt{s}}$, i.e., $\bm{y}_i(\mathtt{s})$, $\underline{\bm{f}}_i$, and $\underline{\bm{h}}_i$, into a shared latent space with a unified dimension of $D$. The projected latent features are summed to yield the initial node embedding: 
\begin{flalign}
    \widetilde{\bm{x}}_i^{\mathtt{s}}&=\bm W_y\bm{y}_i\left(\mathtt{s}\right)+\bm W_h\underline{\bm h}_i
                         +\bm W_f\underline{\bm f}_i.
\end{flalign}

The obtained embedding $\widetilde{\bm{x}}_i^{\mathtt{s}}$ is further processed via a sequential transformation module consisting of normalization, activation, and dropout operations, yielding the initial normalized node feature:
\begin{flalign}
    \bm z^{\tt s}_i{(0)}
 &=\operatorname{LN}_{\rm in}\left[
 \operatorname{Drop}\left(
 \operatorname{GELU}(\operatorname{LN}_{\rm enc}(\widetilde{\bm{x}}_i^{\mathtt{s}}))\right)\right],\label{eq:z0}
\end{flalign}
where $\operatorname{LN}_{\rm enc}(\cdot)$ and $\operatorname{LN}_{\rm in}(\cdot)$ denote two distinct layer normalization modules, $\operatorname{GELU}(\cdot)$ represents the Gaussian error linear unit activation function, and $\operatorname{Drop}(\cdot)$ denotes the dropout operation.

\subsection{Node- and Edge-Aware TransformerConv}
\label{subsec:transformer}

We employ $L$ node- and edge-aware TransformerConv layers to refine node embeddings for the downstream task. We extend the TransformerConv originally proposed for homogeneous graphs \cite{shi2021unimp} to heterogeneous graphs by incorporating node- and edge-aware operations. Specifically, each layer consists of two key steps: node- and edge-aware multi-head attention and message aggregation. 

Let $\bm z_i^{\mathtt{s}}(l-1)$ and $\bm z_i^{\mathtt{s}}(l)$ for $l\in\{1,2,\dots,L\}$ denote the input and output embeddings of the $l$-th layer for node $v_i^{\mathtt{s}}$. In particular, the initial embedding $\bm z_i^{\mathtt{s}}(0)$ is derived from \eqref{eq:z0}. Let $H$ denote the number of attention heads in each layer, where each head operates with feature dimension $D$. We adopt head averaging to preserve the representation width.

\subsubsection{Node- and Edge-Aware Multi-Head Attention} 
At the $l$-th layer, along edge $e_{i,j}^{\mathtt{s},\mathtt{d}}$, the normalized embedding of the destination node serves as the query, while the source node embedding and edge attributes jointly construct the key and value, which are defined respectively as
\begin{flalign}
\bm q_j^{\tt d}\left(l,h\right)=&\bm W_{\rm Q}^{\tt d}\left(l,h\right)\overline{\bm z}_j^{\tt d}\left(l-1\right)+\bm b_Q^{\tt d}\left(l,h\right),\\
\bm\kappa_{i,j}^{{\tt s},{\tt d}}\left(l,h\right)=&\bm W_{\rm K}^{{\tt s}}\left(l,h\right)\overline{\bm z}_i^{\tt s}\left(l-1\right)+\\
&\bm b_{\rm K}^{\tt s}\left(l,h\right)
                              +\bm W_{\rm E}^{{\tt s},{\tt d}}\left(l,h\right){\bm e}_{i,j}^{\mathtt{s},\mathtt{d}},\nonumber\\
{\bm g}_{i,j}^{{\tt s},{\tt d}}\left(l,h\right)=&\bm W_{\rm V}^{{\tt s}}\left(l,h\right)\overline{\bm z}_i^{\tt s}\left(l-1\right)+\bm b_{\rm V}^{\tt s}\left(l,h\right)
                              \\&+\bm W_{\rm E}^{{\tt s},{\tt d}}\left(l,h\right)\bm e_{i,j}^{\mathtt{s},\mathtt{d}},\nonumber
\end{flalign}
where
\begin{equation}
    \overline{\bm z}_i^{\mathtt{s}}\left(l-1\right)=\operatorname{LN}_l\left({\bm z}_i^{\mathtt{s}}\left(l-1\right)\right),
\end{equation}
and the node projection query, key, and value matrices $\bm W_{\mathrm{Q}}^{\mathtt{d}}(l,h)$, $\bm W_{\mathrm{K}}^{\mathtt{s}}(l,h)$, $\bm W_{\mathrm{V}}^{\mathtt{s}}(l,h)\in\mathbb{R}^{D\times D}$
are equipped with corresponding bias vectors $\bm b_{\mathrm{Q}}^{\mathtt{d}}(l,h)$, $\bm b_{\mathrm{K}}^{\mathtt{s}}(l,h)$, $\bm b_{\mathrm{V}}^{\mathtt{s}}(l,h)\in\mathbb{R}^{D}$, respectively, while
$\bm W_{\mathrm{E}}^{\mathtt{s},\mathtt{d}}(l,h)\in\mathbb{R}^{D\times 2}$ is bias-free. Here, the edge features $\bm e_{i,j}^{\mathtt s,\mathtt d}$ are not updated across layers; each layer uses its own projection $\bm W_{\rm E}^{\mathtt s,\mathtt d}(l,h)$, and the same projected edge embedding is added to both the key and the value.

The incoming neighborhood of node $v_j^{\mathtt{d}}$ is denoted by $\mathcal{N}_j^-=\mathcal{V}\setminus\{v_j^{\mathtt{d}}\}$. The $h$-th head computes the attention coefficient for the value ${\bm g}_{i,j}^{{\tt s},{\tt d}}(l,h)$ as
\begin{flalign}
    a_{i,j}^{\tt s, \tt d}\left(l,h\right)
 &=\frac{\exp\left(\frac{\left(\bm q_j^{\tt d}\left(l,h\right)\right)^T\bm\kappa_{i,j}^{\tt s,\tt d}\left(l,h\right)}{\sqrt D}\right)}
 {\sum_{v_{i'}^{\mathtt{s}'}\in\mathcal N_j^-}
 \exp\left(\frac{\left(\bm q_j^{\tt d}\left(l,h\right)\right)^T\bm\kappa_{i^{\prime},j}^{\mathtt{s}',\mathtt{d}}\left(l,h\right)}{\sqrt D}\right)}.
\end{flalign}

\subsubsection{Message Aggregation and Residual Update}
Node $v_j^{\mathtt{d}}$ aggregates attention-weighted value vectors from its neighborhood to form the message as
\begin{flalign}
    \bm m_{j}^{\tt d}\left(l\right)
 =&\bm W_{\rm S}^{\tt d}\left(l\right)\overline{\bm z}_j^{\mathtt{d}}\left(l-1\right)+\bm b_{\rm S}^{\tt d}\left(l\right)\\
 &+\frac1{H}\sum_{h=1}^{H}\sum_{v_i^{\mathtt{s}}\in\mathcal N_j^-}
       \operatorname{Drop}_{\rm att}\left(a_{i,j}^{\tt s, \tt d}\left(l,h\right)\right)
       {\bm g}_{i,j}^{{\tt s},{\tt d}}\left(l,h\right),\nonumber
\end{flalign}
where $\bm W_{\rm S}^{\tt d}(l)\in\mathbb{R}^{D\times D}$ and
$\bm b_{\rm S}^{\tt d}(l)\in\mathbb{R}^{D}$ parameterize the root transformation.

The embedding of node $v_{j}^{\mathtt{d}}$ is updated via a residual connection:
\begin{flalign}
    {\bm z}_j^{\tt d}\left(l\right)
 &={\bm z}_j^{\tt d}\left(l-1\right)+\operatorname{Drop}_{\rm res}\left(\bm m_{j}^{\tt d}\left(l\right)\right).
\end{flalign}

For notation simplicity, we let \(\widehat{\bm x}^{\tt s}_i = {\bm z}_i^{\tt s}(L)\) denote the learned node embedding for the subsequent beamforming generation task. That is, the shared node encoder and node- and edge-aware TransformerConv map \(\{{\bm x}_i^{\mathtt s}\}\) to \(\{\widehat{\bm x}_i^{\mathtt s}\}\). For notational simplicity, \(\widehat{\bm x}_i\) denotes the learned embedding of node \(v_i\), irrespective of its node type.

\subsection{Structured Beamforming Generation}
\label{sec:beam_generation}

This module aims to generate the desired beamforming solution from \(\{\widehat{\bm x}_i^{\mathtt s}\}\). For each vector in \(\{\bm w_m, \bm v_n\}\), we decompose it into a power component and a direction component as
\begin{flalign}\label{eq:beam_function}
    {\bm w}_m=\sqrt{p^{{\rm P}}_m}\overline{\bm w}_m~{\rm and}~{\bm v}_n=\sqrt{p^{{\rm S}}_n}\overline{\bm v}_n,
\end{flalign}
where \(p^{\mathrm{P}}
_m\) and $p^{\mathrm{S}}_n$ denote the power components satisfying $\sum_{m=1}^M p^{\mathrm{P}}_m\le P_{\rm P}$ and $\sum_{n=1}^N p^{\mathrm{S}}_n\le P_{\rm S}$, respectively, and \(\overline{\bm w}_m\) and \(\overline{\bm v}_n\) represent the unit-norm direction components.

For the satellite, we employ two networks denoted by \(\mathcal H_{\mathrm{cov}}^{\mathrm{P}}\) and \(\mathcal H_{\mathrm{rdg}}^{\mathrm{P}}\) to generate the PU direction components, and another two parallel networks \(\mathcal H_{\mathrm{sh}}^{\mathrm{P}}\) and \(\mathcal H_{\mathrm{bud}}^{\mathrm{P}}\) to produce their power components. Specifically, \(\mathcal H_{\mathrm{cov}}^{\mathrm{P}}\), \(\mathcal H_{\mathrm{rdg}}^{\mathrm{P}}\), \(\mathcal H_{\mathrm{sh}}^{\mathrm{P}}\), and \(\mathcal H_{\mathrm{bud}}^{\mathrm{P}}\) control covariance weighting (cov), ridge regularization (rdg), relative power sharing (sh), and budget utilization (bud), respectively. These networks share an identical functional form but possess independent parameters, as given by
\begin{flalign}\label{eq:h_P}
\mathcal H_\tau^{\mathrm{P}}(\bm x)
&=\bm W_{\tau,2}^{\mathrm{P}}\operatorname{Drop}\left(
\operatorname{GELU}\left(\bm W_{\tau,1}^{\mathrm{P}}\bm x+\bm b_{\tau,1}^{\mathrm{P}}\right)\right)+b_{\tau,2}^{\mathrm{P}},
\end{flalign}
where \(\tau\in\{\mathrm{cov},\mathrm{rdg},\mathrm{sh},\mathrm{bud}\}\), and \(\bm W_{\tau,2}^{\mathrm{P}}\), \(\bm W_{\tau,1}^{\mathrm{P}}\), \(\bm b_{\tau,1}^{\mathrm{P}}\), \(b_{\tau,2}^{\mathrm{P}}\) are learnable parameters. Here, \(\bm x\in\mathbb{R}^D\) denotes a node embedding \(\widehat{\bm x}_i\) or the graph mean \(1/K\sum_{i=1}^{K}\widehat{\bm x}_i\). 

Similarly, for the BS, we adopt \(\mathcal H_{\mathrm{cov}}^{\mathrm{S}}\), \(\mathcal H_{\mathrm{rdg}}^{\mathrm{S}}\), \(\mathcal H_{\mathrm{sh}}^{\mathrm{S}}\), and \(\mathcal H_{\mathrm{bud}}^{\mathrm{S}}\), which follow the same functional form as \eqref{eq:h_P} but are equipped with distinct trainable parameters.

\subsubsection{Direction Component Learning}
\label{subsec:covariance}
The unit-norm beam directions are derived from the learned covariance matrices via graph-conditioned ridge regularization.

\paragraph{Covariances}

The weighted covariances are respectively given by
\begin{flalign}
\
\bm C^{\mathrm{P}}&=\sum\nolimits_{i=1}^{K}\omega_i^{\tt P}\bm f_i\bm f_i^H
,~
\bm C^{\mathrm{S}}=\sum\nolimits_{i=1}^{K}\omega_i^{\tt S}\bm h_i\bm h_i^H
,
\end{flalign}
where \(\omega_i^{\mathrm{S}}\) and \(\omega_i^{\mathrm{P}}\) denote the  learned positive weights, controlling the contribution of node \(v_i^{\mathtt{s}}\) to the BS and satellite covariances, respectively. These weights are generated by
\begin{flalign}
\begin{cases}
    \omega_i^{\tt S}
 &=\exp\left(\operatorname{clip}
       (\mathcal H_{\rm cov}^{\rm S}\left(\widehat{\bm x}_i\right),c_{\min},c_{\max})\right),\\
\omega_i^{\tt P}
 &=\exp\left(\operatorname{clip}
       (\mathcal H_{\rm cov}^{\rm P}\left(\widehat{\bm x}_i\right),c_{\min},c_{\max})\right),
       \end{cases}\label{eq:direction1}
\end{flalign}
where \(\operatorname{clip}(x)=\min\{\max(x,x_{\min}),x_{\max}\}\), and $x_{\min}$ and $x_{\max}$ denote the pre-defined lower and upper clipping bounds.

\paragraph{Instance-Adaptive Ridge}
The ridge regularization coefficients \(\varrho^{\mathrm{P}}\) and \(\varrho^{\mathrm{S}}\) are defined as
\begin{flalign}
\varrho^{\rm P}&=\exp\left(\operatorname{clip}
                       \left(\theta^{\rm P},r_{\min},r_{\max}\right)\right)\exp\left(\Delta^{\rm P}\right)\frac{\operatorname{tr}\left(\bm C^{\rm P}\right)}{N_{\rm P}},\\
\varrho^{\rm S}&=\exp\left(\operatorname{clip}
                       \left(\theta^{\rm S},r_{\min},r_{\max}\right)\right)\exp\left(\Delta^{\rm S}\right)\frac{\operatorname{tr}\left(\bm C^{\rm S}\right)}{N_{\rm S}},
\end{flalign}
where learnable \(\theta^{\mathrm{P}}\) and \(\theta^{\mathrm{S}}\) are shared across different channel realizations. Here, \(\Delta^{\mathrm{P}}\) and \(\Delta^{\mathrm{S}}\) denote the bounded readout correction terms, which are computed via
\begin{flalign}
\begin{cases}
\Delta^{\rm P}&=\operatorname{clip}
                \left(\mathcal H_{\rm rdg}^{\rm P}\left(\frac1K\sum_{i=1}^{K}\widehat{\bm x}_i\right),d_{\min},d_{\max}\right),\\
\Delta^{\rm S}&=\operatorname{clip}
                \left(\mathcal H_{\rm rdg}^{\rm S}\left(\frac1K\sum_{i=1}^{K}\widehat{\bm x}_i\right),d_{\min},d_{\max}\right).
\end{cases}
\label{eq:method-ridge}
\end{flalign}


\paragraph{Regularized Beam Direction}
The unnormalized beam directions are obtained by solving the regularized
linear equations:
\begin{flalign}
&\left({\bm C}^{\rm P}+\varrho^{\rm P}\bm I_{N_{\rm P}}\right)
\widehat{\bm w}_m=\bm f_{m},~
\left({\bm C}^{\rm S}+\varrho^{\rm S}\bm I_{N_{\rm S}}\right)
\widehat{\bm v}_n
=\bm h_n.
\label{eq:method-ridge-solve}
\end{flalign}
Subsequently, the unit-norm beam directions are derived as
\begin{flalign}
\overline{\bm w}_m=\frac{\widehat{\bm w}_m}{\|\widehat{\bm w}_m\|_2}~{\rm and}~\overline{\bm v}_n
&=\frac{\widehat{\bm v}_n}{\|\widehat{\bm v}_n\|_2}.
\label{eq:method-direction-normalization}
\end{flalign}

\subsubsection{Power Component Learning}
\label{subsec:power_allocation}

We learn power sharing and budget utilization coefficients across users to yield the power allocation under power budget constraints.

\paragraph{Relative Power Sharing}
We derive the power sharing coefficients for PU $m$ and  SU $n$ as
\begin{flalign}
    &\alpha_{m}^{\rm P}
    = \frac{\exp\left(\mathcal H_{\rm sh}^{\rm P}\left(\widehat{\bm x}_{m}^{\tt P}\right)/T\right)}
    {\sum_{m^{\prime}\in\cal M}\exp\left(\mathcal H_{\rm sh}^{\rm P}\left(\widehat{\bm x}_{m^{\prime}}^{\tt P}\right)/T\right)}\in(0,1],\\
    &\alpha_n^{\rm S}
    = \frac{\exp\left(\mathcal H_{\rm sh}^{\rm S}\left(\widehat{\bm x}_n^{\tt S}\right)/T\right)}
    {\sum_{n^{\prime}\in\cal N}\exp\left(\mathcal H_{\rm sh}^{\rm S}\left(\widehat{\bm x}_{n^{\prime}}^{\tt S}\right)/T\right)}\in(0,1],
\end{flalign}
where $T>0$ denotes the temperature parameter.

The maximum available power for PU $m$ and SU $n$ is given by \(\alpha_{m}^{\mathrm{P}}P_{\mathrm{P}}\) and \(\alpha_{n}^{\mathrm{S}}P_{\mathrm{S}}\), respectively.
\paragraph{Budget Utilization}
We derive the budget utilization coefficients for PUs and SUs as
\begin{flalign}
\beta_{\mathrm{P}}&=\sigma
       \left(\frac1M\sum\nolimits_{m\in\mathcal M}\mathcal H_{\mathrm{bud}}^{\mathrm{P}}\left(\widehat{\bm x}^{\mathtt{P}}_m\right)\right)\in\left(0,1\right),\\
\beta_{\mathrm{S}}&=\sigma
       \left(\frac1N\sum\nolimits_{n\in\mathcal N}\mathcal H_{\mathrm{bud}}^{\mathrm{S}}\left(\widehat{\bm x}^{\mathtt{S}}_n\right)\right)\in\left(0,1\right),
\end{flalign}
where $\sigma(\cdot)$ denotes the sigmoid function.

\paragraph{Constrained Power Allocation}

Combining the power sharing coefficients and the budget utilization coefficients, we obtain the transmit power for PU $m$ and SU $n$ as
\begin{flalign}
    p_m^{\rm P}
    = \beta_{\rm P}\alpha_m^{\rm P}P_{\rm P}~{\rm and}~p_n^{\rm S}
    = \beta_{\rm S}\alpha_n^{\rm S}P_{\rm S},
\end{flalign}
which satisfy $\sum_{m=1}^M p^{\mathrm{P}}_m\le P_{\rm P}$ and $\sum_{n=1}^N p^{\mathrm{S}}_n\le P_{\rm S}$.

Then, following \eqref{eq:beam_function}, we can recover the desired beamforming vectors \(\{\bm w_m, \bm v_n\}\) as the output of CRNet, which satisfy the power budget constraints \eqref{eq:power:1} and \eqref{eq:power:2}.

\section{QoS-Aware Loss Function and Refinement}
\label{sec:qos_framework}

Although the power budget constraints \eqref{eq:power:1} and \eqref{eq:power:2} are inherently satisfied by model construction, the QoS rate constraints \eqref{eq:rate:1} and \eqref{eq:rate:2} cannot be rigorously guaranteed, leading to a critical challenge for practical QoS-constrained transmission optimization. Most existing works only focus on training loss design but omit refinement operations during the test phase, which further limits the constraint feasibility of the learned transmission design. 

To address this issue, we first devise a QoS-aware loss function to embed constraint awareness into the model training process. Subsequently, we present a dedicated QoS-aware refinement mechanism to further improve the constraint feasibility rate during the test phase.

\subsection{QoS-Aware Loss Function}
\label{sec:qos_learning}

Before defining the training loss function, we first introduce the penalty terms corresponding to the obtained beamforming vectors \(\{\bm w_m, \bm v_n\}\).

For PU $m$, we define the normalized rate deficit \(\delta^{\rm P}_m(\{\bm w_m, \bm v_n\})\) and the aggregate PU constraint violations \(V_{\rm P}\) as
\begin{flalign}
\delta_m^{\rm P}\left(\{\bm w_m, \bm v_n\}\right)
= &\frac{[r_{\rm P}-R_{{\rm P},m}\left(\{\bm w_m, \bm v_n\}\right)]_+}{\max\left(r_{\rm P},1\right)},\\
V_{\rm P}\left(\{\bm w_m, \bm v_n\}\right)=&\max_{m\in\cal M}\delta_m^{\rm P}\left(\{\bm w_m, \bm v_n\}\right)\label{eq:VP}\\
       &+\frac1M\sum\nolimits_{m\in{\cal M}}\delta_m^{\rm P}\left(\{\bm w_m, \bm v_n\}\right).\nonumber
\end{flalign}
Here, \([x]_+ = \max(x,0)\) such that $\delta_m^{\rm P}(\{\bm w_m, \bm v_n\})$ penalizes only users whose achievable rates fall below the required thresholds. The adopted normalization in $\delta_m^{\rm P}(\{\bm w_m, \bm v_n\})$ yields a relative rate deficit for \(r_{\rm P} \ge 1\) while avoiding excessive amplification of constraint shortfalls for \(r_{\rm P}< 1\). In \(V_{\rm P}(\{\bm w_m, \bm v_n\})\), the maximum and mean operations capture the worst-case PU deficit and the average deficit across all PUs, respectively. Similarly, we define \(\delta_n^{\rm S}(\{\bm w_m, \bm v_n\})\) and \(V_{\rm S}(\{\bm w_m, \bm v_n\})\) for SU $n$.

For a mini-batch \(\mathcal I\), the QoS-aware training loss is given by \eqref{eq:method-training-loss}, where the superscript \((q)\) represents the index of each sample within the mini-batch. To balance the sum rate against linear QoS penalties, we adopt adaptive multipliers \(\lambda_{\rm S},\lambda_{\rm P}\ge0\), as well as a quadratic penalty with fixed coefficient \(\varpi_{\rm QoS}>0\).
\begin{figure*}[t]
\begin{flalign}
\mathcal{L}
= -\frac{1}{|\mathcal{I}|}
\sum\limits_{q\in\mathcal{I}}
\Bigg[&\sum\limits_{m\in \cal M}  R_{{\rm P},m}\left(\left\{{\bm w}^{\left(q\right)}_m,{\bm v}^{\left(q\right)}_n\right\} \right)+ \sum\limits_{n\in \cal N} R_{{\rm S},n}\left(\left\{{\bm w}_m^{\left(q\right)},{\bm v}_n^{\left(q\right)}\right\} \right)
-\lambda_{\rm P}V_{\rm P}\left(\left\{\bm w_m^{\left(q\right)}, \bm v_n^{\left(q\right)}\right\}\right)
-\lambda_{\rm S}V_{\rm S}\left(\left\{\bm w_m^{\left(q\right)}, \bm v_n^{\left(q\right)}\right\}\right) \nonumber\\
&-\frac{\varpi_{\rm QoS}}{2}
\left(
V_{\rm P}^2\left(\left\{\bm w_m^{\left(q\right)}, \bm v_n^{\left(q\right)}\right\}\right)
+V_{\rm S}^2\left(\left\{\bm w_m^{\left(q\right)}, \bm v_n^{\left(q\right)}\right\}\right)
\right)
\Bigg]\label{eq:method-training-loss}
\end{flalign}
\hrule
\end{figure*}

Specifically, the adjustment of \(\lambda_{\rm S}\) and \(\lambda_{\rm P}\ge0\) is detailed as follows. We use the superscript $(e)$ to denote the epoch index. We initialize
$\lambda_{\rm P}^{(0)}=\lambda_{\rm S}^{(0)}=\lambda_{\rm init}$ before training, while keeping  $\lambda_{\rm P}^{(e)}$ and $\lambda_{\rm S}^{(e)}$ fixed within epoch $e$. Let $\overline V_{\rm P}^{(e)}$ and $\overline V_{\rm S}^{(e)}$
denote the averages of
$V_{\rm P}(\{\bm w_m,\bm v_n\})$ and
$V_{\rm S}(\{\bm w_m,\bm v_n\})$
over all training samples processed in epoch $e$. At the end of epoch $e$, the multipliers are
updated as
\begin{flalign}
\begin{cases}
\lambda_{\rm P}^{(e+1)}
=\\
\operatorname{clip}\left(
\left(1-\upsilon_\lambda\right)
\left(\lambda_{\rm P}^{(e)}+\psi_\lambda\overline V_{\rm P}^{(e)}\right)
+\upsilon_\lambda\lambda_{\rm init},
0,\lambda_{\max}\right),\\
\lambda_{\rm S}^{(e+1)}
=\\
\operatorname{clip}\left(
\left(1-\upsilon_\lambda\right)
\left(\lambda_{\rm S}^{(e)}+\psi_\lambda\overline V_{\rm S}^{(e)}\right)
+\upsilon_\lambda\lambda_{\rm init},
0,\lambda_{\max}\right),
\end{cases}
\label{eq:method-dual-update}
\end{flalign}
where $\psi_\lambda>0$ controls the contribution of the average
constraint violation, while $0<\upsilon_\lambda<1$ controls
the pull toward $\lambda_{\rm init}\in[0,\lambda_{\max}]$. These updates are excluded from backpropagation.

\subsection{QoS-Aware Refinement During Test Phase}
\label{subsec:rpr}

After training, CRNet may still fail to satisfy these QoS constraints, especially under scenarios with poor channel conditions. One costly remedy is to augment the training dataset. However, we instead adopt a lightweight refinement mechanism to mitigate such constraint violations without additional data collection.

The proposed QoS-aware refinement mechanism first recomputes the power allocation and scales it to match the power budget. Furthermore, a selection strategy between the refined power allocation and the vanilla power allocation is adopted to guarantee that the refinement operation never degrades the output performance of CRNet.

\subsubsection{Power Allocation Recomputation}

Given the unit-norm beam directions $\overline{\bm w}_m$ and
$\overline{\bm v}_n$ derived from
\eqref{eq:method-direction-normalization}, we keep these directions
fixed and recompute the transmit powers
$\widetilde p_m^{\rm P}$ and $\widetilde p_n^{\rm S}$
for PUs and SUs, respectively.
By setting each user's SINR to the corresponding threshold $2^{r_{\rm P}}-1$ or $2^{r_{\rm S}}-1$,  we obtain the following linear equations \cite{yates1995framework}:
\begin{flalign}
\begin{cases}
\widetilde p_m^{\rm P}
 &=\frac{2^{r_{\rm P}}-1}
 {|\bm f_m^H\overline{\bm w}_m|^2}
 \Bigg(
 \sum\nolimits_{m^{\prime}\in{\cal M}\setminus{\{m\}}}
 |\bm f_m^H\overline{\bm w}_{m^{\prime}}|^2
 \widetilde p_{m^{\prime}}^{\rm P}\\
 &+
 \sum\nolimits_{n^{\prime}\in{\cal N}}
 |\bm h_m^H\overline{\bm v}_{n^{\prime}}|^2
 \widetilde p_{n^{\prime}}^{\rm S}+\sigma^2
 \Bigg),~m\in \cal M,
\\
\widetilde p_n^{\rm S}
 &=\frac{2^{r_{\rm S}}-1}
 {|\bm h_n^H\overline{\bm v}_n|^2}
 \Bigg(
 \sum\nolimits_{n^{\prime}\in{\cal N}\setminus{\{n\}}}
 |\bm h_n^H\overline{\bm v}_{n'}|^2
 \widetilde p_{n'}^{\rm S}\\
 &+
 \sum\nolimits_{m^{\prime}\in{\cal M}}
 |\bm f_n^H\overline{\bm w}_{m'}|^2
 \widetilde p_{m'}^{\rm P}+\sigma^2
 \Bigg),~n\in {\cal N}.
\end{cases}
\label{eq:method-refinement-solve}
\end{flalign}

By solving \eqref{eq:method-refinement-solve}, if we obtain positive and finite \(\{\widetilde p_m^{\rm P},\widetilde p_n^{\rm S}\}\) that satisfies
\begin{flalign}
\sum\nolimits_{m\in \cal M}\widetilde p_m^{\rm P}
 &\le P_{\rm P}~{\rm and}~
\sum\nolimits_{n\in \cal N}\widetilde p_n^{\rm S}
 \le P_{\rm S},
\label{eq:method-refinement-budgets}
\end{flalign}
we scale $\{\widetilde p_m^{\rm P},\widetilde p_n^{\rm S}\}$ by a common factor 
\begin{flalign}
s_{\rm ref}
 &=\min\left\{
 \frac{P_{\rm P}}{\sum_{m\in\cal M}\widetilde p_m^{\rm P}},
 \frac{P_{\rm S}}{\sum_{n\in \cal N}\widetilde p_n^{\rm S}}
 \right\}\ge1,
\label{eq:method-refinement-scale}
\end{flalign}
which  allows at least one transmitter to reach its power budget, as we consider the sum-rate maximization problem. 

Then, the refined beamforming vectors are reconstructed as
\begin{flalign}
\bm w_m^{\rm ref}
 &=\sqrt{s_{\rm ref}\widetilde p_m^{\rm P}}\,
 \overline{\bm w}_m~{\rm and}~
\bm v_n^{\rm ref}=\sqrt{s_{\rm ref}\widetilde p_n^{\rm S}}\,
 \overline{\bm v}_n.
\label{eq:method-refined-beams}
\end{flalign}

\subsubsection{Power Allocation Selection}

After the power allocation recomputation, we can obtain two sets of power allocation results, i.e., \(\{\bm w_m,\bm v_n\}\) directly output by CRNet and \(\{\bm w_m^{\rm ref},\bm v_n^{\rm ref}\}\) derived from \eqref{eq:method-refined-beams}. The following selection protocol is adopted:
\begin{itemize}
    \item \(\{\bm w_m,\bm v_n\}\) is retained if we fail to solve \eqref{eq:method-refinement-solve}, e.g., we obtain nonfinite or nonpositive \(\{\widetilde p_m^{\rm P},\widetilde p_n^{\rm S}\}\), the powers violate \eqref{eq:method-refinement-budgets}, or the reconstructed solution fails QoS verification. It is also retained when both solutions are feasible and its sum rate is no lower than that of the refined solution;
    \item \(\{\bm w_m^{\rm ref},\bm v_n^{\rm ref}\}\) is selected if the refinement is successful and QoS-feasible, and either \(\{\bm w_m,\bm v_n\}\) is infeasible or the refined solution yields a higher sum rate.
\end{itemize}

We note that there exists a case where both \(\{\bm w_m,\bm v_n\}\) and \(\{\bm w_m^{\rm ref},\bm v_n^{\rm ref}\}\) are infeasible, indicating that the formulated problem cannot be solved by the proposed approach.

\section{Experimental Evaluation}
\label{sec:experiments}

This section evaluates the proposed CRNet through comprehensive comparisons with existing methods and conducts extensive ablation studies to validate the efficacy of feature construction, network architecture design, loss function formulation, and QoS-aware refinement.

\subsection{Experimental Setup}
\label{subsec:setup}

\subsubsection{Simulation Scenarios}

We consider four CSTN scenarios, with the antenna configurations, numbers of PUs and SUs, and transmit power budgets of the satellite and BS summarized in Table~\ref{tab:scenarios}. Scenario \#3 matches the canonical antenna and user dimensions adopted in~\cite{lin2018joint}, while the remaining scenarios evaluate the adaptability of CRNet to diverse setups. 
 The power budgets of the satellite and BS follow the rule of 20~kW per PU and 1~W per SU, and the QoS requirements are uniformly set as \(r_{\rm P}=r_{\rm S}=1\)~bit/s/Hz for each user, such that QoS violations can be attributed to insufficient available degrees of freedom.

\begin{table}[t]
\centering
\caption{Simulation Scenarios
($r_{\rm P}=r_{\rm S}=1$~bit/s/Hz)}
\label{tab:scenarios}
\resizebox{\columnwidth}{!}{%
\begin{tabular}{cccccc}
\toprule
\multirow{2}{*}{Scen.} &
{\#Antenna} &
\multirow{2}{*}{BS UPA} &
{(\#PU,\#SU)} &
Satellite  &
BS Power \\
 &
$(N_{\rm P},N_{\rm S})$ &
 &
$(M,N)$ &
 Power $P_{\rm P}$&
 $P_{\rm S}$\\
\midrule
\#1  & $(2,2)$  & $1\times2$ & $(2,1)$ & 40 kW & 1 W\\
\#2  & $(8,8)$  & $2\times4$ & $(6,4)$ & 120 kW & 4 W\\
\#3  & $(7,16)$ & $4\times4$ & $(3,1)$ & 60 kW & 1 W\\
\#4 & $(8,16)$ & $4\times4$ & $(4,4)$ & 80 kW & 4 W\\
\bottomrule
\end{tabular}}
\vspace{-0.3 cm}
\end{table}

The satellite and terrestrial channel models are specified in Section~\ref{sec:system}, where the key simulation parameters common to the four scenarios are summarized in Table~\ref{tab:channel}. Parameters explicitly specified in \cite{lin2018joint} are adopted whenever applicable, while channel realizations are generated via Monte Carlo sampling. The peak gain, 3-dB beamwidths, and vertical boresight of the BS antenna elements follow the single-element radiation pattern in \cite[Table~7.3-1]{3gpp38901}.

\subsubsection{Datasets}
For each scenario, we randomly generate 20,000 source samples, each of which corresponds to a graph characterizing the scenario. Under each training seed, a deterministic permutation splits these samples into 12,000 optimization, 2,000 validation, and 6,000 internal-test samples. An additional 1,000-sample holdout set is generated from a non-overlapping channel-seed range for backbone comparisons (cf. Table~\ref{tab:backbone}) and trainable ablation studies (cf. Tables~\ref{tab:EdgeFeature}--\ref{tab:loss-ablation}). The same holdout set is also used for the QoS-aware refinement ablation in Table~\ref{tab:rpr-ablation}. Since this holdout set guided the prior backbone selection, it cannot be treated as a fully independent test set for this selection process. The comparison among CRNet, RZF, and SCA adopts 500 samples per scenario (cf. Table~\ref{tab:overall}), while the user-count scalability experiment uses 500 instances for each of the sixteen shifts (cf. Table~\ref{tab:transfer}). These evaluation datasets are kept disjoint.

\begin{table}[t]
\centering
\caption{Dataset Generation and Evaluation Settings.}
\label{tab:channel}
\footnotesize
\begin{tabular}{p{0.48\columnwidth}p{0.40\columnwidth}}
\toprule
Item & Value\\
\midrule
Carrier frequency $f_c$ & $20$~GHz\\
{GEO altitude $H_{\rm GEO}$} & {$35{,}786$~km}\\
{Satellite peak gain $b_{\max}$ } & {$52$~dB}\\
{Satellite beamwidth $\varphi_{3{\rm dB}}$} & $0.4^\circ$ \\
{Outer beam-center radius} & {$2\varphi_{3{\rm dB}}=0.8^\circ$}\\
{PU angular sampling} & {Uniform within a $0.4^\circ$ disk}\\
{Rain fading $\ln(20\log_{10}(\xi_i))$} & ${\cal N}(-3.125,1.591^2)$\\
Rain fading $\bm p_i$ & element-wise ${\cal U}[0,2\pi)$\\
{Noise power $\sigma^2$} & {$2.07\times10^{-13}$~W}\\
{BS element peak gain / loss cap} & {$8$~dBi / $20$~dB}\\
{BS horizontal / vertical beamwidth} & {$65^\circ$ / $65^\circ$}\\
{BS vertical boresight} & {$90^\circ$}\\
{BS / user height} & {$10$ / $1.5$~m}\\
{User coordinate sampling} & {Uniform over a half annulus }\\
Inner / outer radius of annulus & {$10$ / $200$~m}\\
{Number of NLoS paths $P$} & {$3$}\\
{NLoS azimuth  perturbation std.} & {$10^\circ$}\\
{NLoS elevation  perturbation std.} & { $5^\circ$}\\
{NLoS relative path loss} & {Uniform over $5$--$10$~dB}\\
\midrule
Training source / native holdout & 20,000 / 1,000 graph samples\\
Optimization / validation / test & 12,000 / 2,000 / 6,000\\
SCA / scalability test per case & 500\\
\bottomrule
\end{tabular}
\vspace{-0.3 cm}
\end{table}

\subsubsection{Training Setup}
Learned models are trained with seeds 42, 43, and 44 under the configurations listed in Table~\ref{tab:train}. The training objective is to minimize the loss function \eqref{eq:method-training-loss}, while the QoS-aware refinement module is excluded from backpropagation. For checkpoint selection, we evaluate outputs of the QoS-aware refinement on the validation set. The selection criterion prioritizes higher QoS feasibility, followed by lower $V_{\rm P}(\{\bm w_m, \bm v_n\})$ and $V_{\rm S}(\{\bm w_m, \bm v_n\})$, and higher sum rate. In case of an exact tie, the earlier checkpoint is preserved. 

\begin{table}[t]
\centering
\caption{{Model and Training Settings.}}
\label{tab:train}
\footnotesize
\begin{tabular}{p{0.48\columnwidth}p{0.40\columnwidth}}
\toprule
Item & Value\\
\midrule
Role / directed-edge widths & 2 / 2\\
Representation / per-head width {$D$} & 64 / 64\\
Layers {$L$} / heads {$H$} / dropout & 2 / 4 / 0.03\\
Share temperature $T$ & 0.5\\
Optimizer / scheduler & AdamW / none\\
Learning rate / weight decay & $10^{-3}$ / $10^{-4}$\\
Batch size {$|\mathcal I|$} / epochs / patience & 256 / 200 / 35\\
Gradient-norm clipping & 5\\
Quadratic QoS coefficient {$\varpi_{\rm QoS}$} & 0.5\\
{$(\lambda_{\rm init},\psi_\lambda,\lambda_{\max},\upsilon_\lambda)$} & 10 / 25 / 300 / 0.02\\
QoS tolerance $\epsilon_{\rm QoS}$ & $10^{-6}$\\
Covariance clip $(c_{\min},c_{\max})$ & $(-8,8)$\\
Ridge correction clip $(d_{\min},d_{\max})$ & $(-4,4)$\\
Ridge-prior clip $(r_{\min},r_{\max})$ & $(-12,8)$\\
\bottomrule
\end{tabular}
\vspace{-0.3 cm}
\end{table}

\subsubsection{Comparison Protocol and Baselines}

The results of all learned models are reported as means \(\pm\) sample standard deviations across seeds 42, 43, and 44, computed from per-seed metrics to quantify seed-induced variation. The no-output cases of SCA, which correspond to CVX statuses of Unbounded, Failed, and Overdetermined, are retained and counted as infeasible cases. 

The backbone comparison (cf. Table~\ref{tab:backbone}) includes multilayer perceptron (MLP), graph convolutional network (GCN) \cite{kipf2017gcn}, GAT \cite{velickovic2018gat}, GATv2 \cite{brody2022gatv2}, graph isomorphism network with edge features (GINE) \cite{hu2020pretraining}, TransformerConv \cite{shi2021unimp}, Het-GATv2, and Het-GINE. All backbones share the same shared node encoder, structured beamforming generation module, training setup, and QoS-aware refinement. The MLP variant excludes message passing; GCN and GAT utilize graph topology without edge descriptors. The remaining backbones take the manually defined edge features as inputs. These backbone comparisons are not parameter-matched.

The heterogeneous ablation study (cf. Table~\ref{tab:heterogeneous}) decouples modifications to the encoder and message-passing modules:
\begin{itemize}
    \item Homo-Graph: The system is modeled as a homogeneous graph with a shared node encoder for both types and homogeneous TransformerConv, which does not distinguish node or edge types during message passing.
     \item Homo-Graph (Wide): An approximately parameter-matched baseline with \(D=86\), compared with \(D=64\) for CRNet, which results in a \(1.03\)–\(1.36\%\) higher parameter count than CRNet.
\item  Het-Enc.: Following the heterogeneous graph representation, a type-aware node encoder is employed.
\item  Homo/Het-TransC.: The  homogeneous/heterogeneous TransformerConv is employed during message passing.
\item  Shared-Enc.: The shared node encoder is employed (cf. Section~\ref{subsec:native_encoder}).
\end{itemize}

\subsubsection{Computer Configuration}
\label{subsec:computer-config}
The DL-based methods and RZF are evaluated on a server with an NVIDIA GeForce RTX~4090 GPU and dual AMD EPYC~9554 CPUs, using PyTorch~2.11.0, CUDA~12.8, and PyTorch Geometric~2.7.0. Each graph sample is constructed and transferred to the GPU prior to timing. Timed measurements follow a warm-up phase of 20 graph samples (8 graph samples for Table~\ref{tab:direct-control}). The SCA baseline is implemented in MATLAB with CVX and the MOSEK solver on a separate Windows machine (Intel(R) Core(TM) Ultra 9 275HX). 

\subsection{Overall Performance}

\subsubsection{Basic Metric Evaluation}
Table~\ref{tab:overall} compares the feasibility rate, average achievable sum rate, and inference time of the proposed CRNet, the classical RZF method following~\eqref{eq:edge-rzf-reference}, and the SCA method over an identical set of $500$ native test instances per scenario. 

For the feasibility rate, CRNet achieves \(71.07\%\) and \(76.80\%\) in the first two scenarios, outperforming the RZF method (with feasibility rates of \(31.20\%\) and \(2.80\%\)) and approaching the SCA method (with \(72.40\%\) and \(88.60\%\)). These two scenarios are more challenging for the evaluated methods to satisfy the QoS constraints. For the last two scenarios, both SCA and CRNet achieve a \(100\%\) feasibility rate, while RZF incurs a \(15\%\) feasibility loss in Scenario \#4. These results demonstrate the effectiveness of both the network architecture and QoS-aware designs adopted in CRNet.

In terms of the average achievable sum rate, CRNet yields comparable sum rates with the SCA method, especially for Scenarios \#1, \#3, and \#4, with only a slight performance degradation in Scenario \#2.  Although the RZF method achieves the highest sum rate in Scenarios \#1 and \#2, this superiority stems from the fact that its sum rate is averaged over a much smaller set of feasible samples.

Finally, in terms of inference time, both CRNet and the closed-form RZF method operate at the millisecond level, which is substantially lower than that of the SCA method. Moreover, the inference time of the SCA method exhibits scalability with respect to system scales, including the numbers of antennas and users. In contrast, the latency of CRNet and the RZF method is insensitive to these system parameters.

In summary, CRNet combines the strengths of both the SCA and RZF methods. It achieves higher computational efficiency than SCA and superior stability relative to RZF. Moreover, CRNet can act as a high-quality alternative solver to SCA, particularly in scenarios with abundant degrees of freedom.

\subsubsection{Backbone Quality Evaluation}

\begin{table}[t]
\centering
\caption{Feasibility, Sum-Rate, and Inference Time Performance Evaluation}
\label{tab:overall}
\label{tab:sca-native}
\footnotesize
\setlength{\tabcolsep}{4pt}
\begin{adjustbox}{max width=\linewidth}
\begin{tabular}{ccccc}
\toprule
\multirow{2}{*}{Scen.} & \multirow{2}{*}{Method} & Feasibility  & Sum rate & Inference\\
 &  & Rate ($\%$)  & (bits/s/Hz) & Time (ms)\\
\toprule
 & RZF & $31.20$ & $8.012$ & $1.527$\\
\#1 & SCA & $72.40$ & $7.097$ & $2002.256$\\
 & CRNet & $71.07{\pm}0.23$ & $6.452{\pm}0.050$ & $8.067{\pm}0.009$\\
\midrule
 & RZF & $2.80$ & $21.900$ & $1.543$\\
\#2 & SCA & $88.60$ & $19.139$ & $26396.692$\\
 & CRNet & $76.80{\pm}1.04$ & $14.636{\pm}0.031$ & $8.282{\pm}0.011$\\
\midrule
 & RZF & $100.00$ & $20.444$ & $1.538$\\
\#3 & SCA & $100.00$ & $20.508$ & $1717.297$\\
 & CRNet & $100.00{\pm}0.00$ & $20.456{\pm}0.017$ & $8.117{\pm}0.005$\\
\midrule
 & RZF & $85.00$ & $33.055$ & $1.548$\\
\#4 & SCA & $100.00$ & $33.737$ & $21279.602$\\
 & CRNet & $100.00{\pm}0.00$ & $32.369{\pm}0.246$ & $8.267{\pm}0.018$\\
\bottomrule
\end{tabular}
\end{adjustbox}
\end{table}

\begin{table}[t]
\centering
\caption{Backbone Quality Evaluation.}
\label{tab:backbone}
\footnotesize
\setlength{\tabcolsep}{4pt}
\begin{adjustbox}{max width=\linewidth}
\begin{tabular}{ccccc}
\toprule
\multirow{2}{*}{Model} & \multirow{2}{*}{Scen.} & Feasibility  & Sum rate & Inference\\
 &  & Rate ($\%$)  & (bits/s/Hz) & Time (ms)\\
\toprule
\multirow{2}{*}{MLP} & \#1 & $69.07{\pm}0.45$ & $5.326{\pm}0.088$ & $6.032{\pm}0.091$\\
 & \#2 & $66.73{\pm}1.07$ & $13.194{\pm}0.182$ & $6.081{\pm}0.060$\\
 \midrule
\multirow{2}{*}{GCN} & \#1 & $67.93{\pm}0.06$ & $5.827{\pm}0.058$ & $6.462{\pm}0.015$\\
 & \#2 & $67.80{\pm}0.36$ & $13.156{\pm}0.039$ & $6.539{\pm}0.117$\\
 \midrule
\multirow{2}{*}{GAT} & \#1 & $67.87{\pm}0.61$ & $5.845{\pm}0.145$ & $6.581{\pm}0.012$\\
 & \#2 & $68.37{\pm}0.97$ & $13.215{\pm}0.027$ & $6.692{\pm}0.068$\\
 \midrule
  \midrule
\multirow{2}{*}{GATv2} & \#1 & $73.67{\pm}0.31$ & $6.023{\pm}0.103$ & $6.724{\pm}0.110$\\
 & \#2 & $73.60{\pm}0.78$ & $14.182{\pm}0.048$ & $6.817{\pm}0.072$\\
 \midrule
\multirow{2}{*}{GINE} & \#1 & $73.87{\pm}0.38$ & $6.356{\pm}0.022$ & $6.294{\pm}0.027$\\
 &\#2 & $73.10{\pm}0.66$ & $14.329{\pm}0.175$ & $6.333{\pm}0.005$\\
 \midrule
Transformer & \#1 & $73.77{\pm}0.31$ & $6.342{\pm}0.045$ & $6.798{\pm}0.024$\\
 -Conv& \#2 & $74.70{\pm}0.26$ & $14.425{\pm}0.111$ & $6.776{\pm}0.006$\\
 \midrule
  \midrule
\multirow{2}{*}{Het-GATv2} & \#1 & $73.83{\pm}0.23$ & $6.260{\pm}0.080$ & $8.065{\pm}0.252$\\
 & \#2 & $74.63{\pm}0.45$ & $14.414{\pm}0.027$ & $8.095{\pm}0.002$\\
 \midrule
\multirow{2}{*}{Het-GINE} & \#1 & $74.20{\pm}0.30$ & $6.499{\pm}0.016$ & $7.654{\pm}0.024$\\
 & \#2 & $74.57{\pm}1.03$ & $14.551{\pm}0.153$ & $8.099{\pm}0.059$\\
 \midrule
CRNet & \#1 & $74.63{\pm}0.21$ & $6.474{\pm}0.043$ & $8.475{\pm}0.003$\\
(Proposed) & \#2 & $76.43{\pm}0.67$ & $14.520{\pm}0.029$ & $8.899{\pm}0.041$\\
\bottomrule
\end{tabular}
\end{adjustbox}
\end{table}

Table~\ref{tab:backbone} presents the performance of all nine backbones under Scenarios \#1 and \#2, as these two scenarios impose more challenging optimization conditions. Overall, CRNet achieves the highest feasibility rate in both scenarios, while Het-GINE delivers a marginally higher feasible sum-rate (\(6.499\) versus \(6.474\) in Scenario \#1 and \(14.551\) versus \(14.520\) bit/s/Hz in Scenario \#2). This arises because CRNet satisfies QoS constraints for more samples, which can contain poor channel conditions, thereby reducing its average sum rate.

Compared with their homogeneous counterparts GATv2, GINE, and TransformerConv, the heterogeneous extensions (Het-GATv2, Het-GINE, and CRNet) improve both feasibility rate and sum rate in Scenarios \#1 and \#2, which highlights the effectiveness of modeling heterogeneity in CR systems. These six models achieve higher average feasibility rates and feasible sum rates than MLP, GCN, and GAT in both scenarios, which demonstrates the suitability of graph representation and network architecture design for the considered system.

All nine models exhibit similar inference time, demonstrating the fast-inference advantage of well-trained DL models. CRNet boosts the performance at the cost of a very slight increase in inference latency.

\subsection{Ablation Studies}
We conduct seven ablation studies covering edge features (Section~\ref{subsec:edge_features}), network architecture design (Section~\ref{sec:graph_learning}), loss function (Section~\ref{sec:qos_learning}), and QoS-aware refinement (Section~\ref{subsec:rpr}).

\subsubsection{Edge Feature}
\label{subsec:edge-ablation}

We adopt manually defined two-dimensional edge features, i.e., \(\bm{e}_{i,j}^{\mathtt{s},\mathtt{d}}\) (cf. \eqref{eq:method-edge-feature} in Section~\ref{subsec:edge_features}). Table~\ref{tab:EdgeFeature} compares four edge-feature configurations to validate the effectiveness of each component within \(\bm{e}_{i,j}^{\mathtt{s},\mathtt{d}}\). For Scenarios \#1 and \#2, each component of \(\bm{e}_{i,j}^{\mathtt{s},\mathtt{d}}\) improves both the feasibility rate and sum rate. Meanwhile, jointly incorporating the two components yields larger performance gains, especially under Scenario \#2.

\begin{table}[t]
\centering
\caption{Ablation Study: Edge Feature.}
\label{tab:EdgeFeature}
\footnotesize
\setlength{\tabcolsep}{4pt}
\begin{adjustbox}{max width=\linewidth}
\begin{tabular}{ccccc}
\toprule
\multirow{2}{*}{Edge Feature} & \multirow{2}{*}{Scen.} & Feasibility  & Sum rate & Inference\\
 &  & Rate ($\%$)  & (bits/s/Hz) & Time (ms)\\
\toprule
No Edge & \#1 & $69.03{\pm}0.42$ & $5.497{\pm}0.233$ & $8.423{\pm}0.008$\\
Feature & \#2 & $69.87{\pm}0.61$ & $13.168{\pm}0.018$ & $8.664{\pm}0.004$\\\midrule
\multirow{2}{*}{$\bm{e}_{i,j}^{\mathtt{s},\mathtt{d}}[1]$}  & \#1 & $74.17{\pm}0.35$ & $6.275{\pm}0.059$ & $8.399{\pm}0.027$\\
& \#2 & $74.43{\pm}0.21$ & $13.603{\pm}0.053$ & $8.649{\pm}0.018$\\\midrule
\multirow{2}{*}{$\bm{e}_{i,j}^{\mathtt{s},\mathtt{d}}[2]$}  & \#1 & $74.10{\pm}0.46$ & $6.406{\pm}0.008$ & $8.379{\pm}0.008$\\
& \#2 & $74.70{\pm}0.46$ & $14.089{\pm}0.028$ & $8.647{\pm}0.014$\\\midrule
\multirow{2}{*}{$\bm{e}_{i,j}^{\mathtt{s},\mathtt{d}}$} & \#1 & $74.63{\pm}0.21$ & $6.474{\pm}0.043$ & $8.475{\pm}0.003$\\
 & \#2 & $76.43{\pm}0.67$ & $14.520{\pm}0.029$ & $8.899{\pm}0.041$\\
\bottomrule
\end{tabular}
\end{adjustbox}
\vspace{-0.3 cm}
\end{table}

\subsubsection{Network Architecture} We evaluate the key components of CRNet through a series of ablation studies.
\paragraph{Shared Node Encoder and Heterogeneous TransformerConv}
\label{subsec:heterogeneous}
We adopt heterogeneous graph representations to distinguish PUs and SUs and characterize the relations between them. As mentioned, CRNet shares the node encoder between PUs and SUs while employing node- and edge-aware (i.e., heterogeneous) TransformerConv. To verify the effectiveness of heterogeneous graph modeling, we compare several model variants in Table~\ref{tab:heterogeneous}.  As observed in both scenarios, switching from Homo-Graph to heterogeneous models improves both the feasibility rate and feasible sum rate, while Homo-Graph (Wide) yields only negligible performance gains. Adopting heterogeneous node encoder with either homogeneous or  heterogeneous TransformerConv remains inferior to the proposed CRNet. These findings attribute the main performance gain to node- and edge-aware message passing. Simply increasing the capacity of the shared encoder cannot replicate this improvement.  Table~\ref{tab:heterogeneous} also lists the inference latency across the five variants, where heterogeneous modules incur extra computational overhead.

\begin{table}[t]
\centering
\caption{Ablation Study: Shared Node Encoder and Heterogeneous TransformerConv.}
\label{tab:heterogeneous}
\footnotesize
\setlength{\tabcolsep}{4pt}
\begin{adjustbox}{max width=\linewidth}
\begin{tabular}{ccccc}
\toprule
\multirow{2}{*}{Model} & \multirow{2}{*}{Scen.} & Feasibility  & Sum rate & Inference\\
 &  & Rate ($\%$)  & (bits/s/Hz) & Time (ms)\\
\toprule
\multirow{2}{*}{Homo-Graph} & \#1 & $73.77{\pm}0.31$ & $6.342{\pm}0.045$ & $6.798{\pm}0.024$\\
& \#2 & $74.70{\pm}0.26$ & $14.425{\pm}0.111$ & $6.776{\pm}0.006$\\ \midrule
Homo-Graph & \#1 & $74.00{\pm}0.26$ & $6.390{\pm}0.025$ & $6.495{\pm}0.029$\\
(Wide)& \#2 & $74.70{\pm}1.22$ & $14.442{\pm}0.064$ & $6.643{\pm}0.079$\\\midrule
Het-Enc. & \#1 & $74.03{\pm}0.23$ & $6.389{\pm}0.052$ & $6.678{\pm}0.033$\\
Homo-TransC. & \#2 & $73.80{\pm}0.66$ & $14.252{\pm}0.187$ & $6.773{\pm}0.004$\\ \midrule
Het-Enc. & \#1 & $74.47{\pm}0.12$ & $6.443{\pm}0.006$ & $8.386{\pm}0.018$\\
Het-TransC. & \#2 & $76.00{\pm}0.72$ & $14.586{\pm}0.043$ & $8.606{\pm}0.024$\\ \midrule
Shared-Enc.  & \#1 & $74.63{\pm}0.21$ & $6.474{\pm}0.043$ & $8.475{\pm}0.003$\\
Het-TransC. & \#2 & $76.43{\pm}0.67$ & $14.520{\pm}0.029$ & $8.899{\pm}0.041$\\ 
\bottomrule
\end{tabular}
\vspace{-0.3 cm}
\end{adjustbox}
\end{table}

\paragraph{Structured Beamforming Readout}
\begin{table}[t]
\centering
\caption{Ablation Study: Structured Beamforming Readout.}
\label{tab:direct-control}
\footnotesize
\setlength{\tabcolsep}{4pt}
\begin{adjustbox}{max width=\linewidth}
\begin{tabular}{ccccc}
\toprule
\multirow{2}{*}{Scen. } & Beamforming & Feasibility  & Sum rate & Inference\\
 & Generation  & Rate ($\%$)  & (bits/s/Hz) & Time (ms)\\
\toprule
\multirow{2}{*}{\#1} & Direct  & $8.30{\pm}1.21$ & $3.897{\pm}0.066$ & $6.704{\pm}0.085$\\
 & Proposed & $74.63{\pm}0.21$ & $6.474{\pm}0.043$ & $8.159{\pm}0.018$\\\midrule
\multirow{2}{*}{\#2} & Direct & $0.00{\pm}0.00$ & N/A & $6.848{\pm}0.008$\\
 & Proposed & $76.43{\pm}0.67$ & $14.520{\pm}0.029$ & $8.367{\pm}0.001$\\\midrule
\multirow{2}{*}{\#3} & Direct & $0.37{\pm}0.15$ & $4.400{\pm}0.094$ & $6.696{\pm}0.086$\\
 & Proposed & $100.00{\pm}0.00$ & $20.487{\pm}0.016$ & $8.175{\pm}0.013$\\\midrule
\multirow{2}{*}{\#4} & Direct & $0.00{\pm}0.00$ & N/A & $6.796{\pm}0.003$\\
 & Proposed & $100.00{\pm}0.00$ & $32.180{\pm}0.217$ & $8.357{\pm}0.003$\\
\bottomrule
\end{tabular}
\end{adjustbox}
\vspace{-0.3 cm}
\end{table}

Instead of directly outputting beamforming vectors, we adopt a structured generation strategy. Specifically, for each transmitter, we employ two dedicated networks to learn beamforming directions and another two networks to determine power allocation.  Table~\ref{tab:direct-control} compares the direct and structured generation strategies under all four scenarios. The direct generation strategy achieves a feasibility rate of $8.30\%$ in Scenario \#1, $0.37\%$ in Scenario \#3, and zero in both Scenarios \#2 and \#4. Notably, all infeasible cases stem from QoS violations. In contrast, the proposed structured  generation strategy substantially improves both the feasibility rate and sum rate. Nevertheless, this performance gain comes at the cost of higher inference latency due to the introduced additional network modules. Combining the results in Tables \ref{tab:EdgeFeature} and \ref{tab:direct-control}, DL-enabled beamforming design benefits significantly from prior knowledge regarding input feature construction and structured output generation.

\paragraph{Direction Component Learning }
\begin{table}[t]
\centering
\caption{Ablation Study: Direction Component Learning.}
\label{tab:generator-ablation}
\footnotesize
\setlength{\tabcolsep}{4pt}
\begin{adjustbox}{max width=\linewidth}
\begin{tabular}{ccccc}
\toprule
\multirow{2}{*}{Variant } & \multirow{2}{*}{Scen.} & Feasibility  & Sum rate & Inference\\
 &  & Rate ($\%$)  & (bits/s/Hz) & Time (ms)\\
\toprule
Uniform  & \#1 & $68.77{\pm}0.29$ & $6.494{\pm}0.065$ & $8.152{\pm}0.009$\\
 \(\{\omega_u^{\mathrm{S}},\omega_u^{\mathrm{P}}\}\)& \#2 & $54.57{\pm}0.42$ & $14.244{\pm}0.043$ & $8.404{\pm}0.010$\\\midrule
 Zero-Valued & \#1 & $74.17{\pm}0.29$ & $6.453{\pm}0.005$ & $8.180{\pm}0.002$\\
\((\Delta^{\mathrm{P}},\Delta^{\mathrm{S}})\)& \#2 & $72.80{\pm}0.82$ & $13.894{\pm}0.667$ & $8.441{\pm}0.007$\\\midrule
\multirow{2}{*}{Proposed} & \#1 & $74.63{\pm}0.21$ & $6.474{\pm}0.043$ & $8.475{\pm}0.003$\\
& \#2 & $76.43{\pm}0.67$ & $14.520{\pm}0.029$ & $8.899{\pm}0.041$\\
\bottomrule
\end{tabular}
\end{adjustbox}
\vspace{-0.3 cm}
\end{table}

The beamforming direction for each user requires learning two user-specific parameters, i.e., the covariance weights \(\{\omega_u^{\mathrm{S}},\omega_u^{\mathrm{P}}\}\) in \eqref{eq:direction1}, as well as two type-specific parameters, the ridge corrections \((\Delta^{\mathrm{P}},\Delta^{\mathrm{S}})\) in \eqref{eq:method-ridge}.  Table~\ref{tab:generator-ablation} validates the effectiveness of these parameters. As observed, fixing \(\{\omega_i^{\mathrm{S}},\omega_i^{\mathrm{P}}\}\) to
\(1/K\) for all users,
or separately setting
\(\Delta^{\mathrm{P}}=\Delta^{\mathrm{S}}=0\),
reduces the feasibility rate in both scenarios. The former primarily impairs the feasibility rate, while the latter mainly reduces the sum rate.

\subsubsection{Loss Function} We conduct ablation studies to evaluate the penalty terms \(V_{\rm P}(\{\bm w_m, \bm v_n\})\) and \(V_{\rm S}(\{\bm w_m, \bm v_n\})\) in \eqref{eq:VP}, as well as their corresponding penalty weights \(\lambda_{\rm P}\) and \(\lambda_{\rm S}\) embedded in the loss function \eqref{eq:method-training-loss}.
\label{subsec:qos-aggregation}

\paragraph{Penalty Terms \(V_{\rm P}(\{\bm w_m, \bm v_n\})\) and \(V_{\rm S}(\{\bm w_m, \bm v_n\})\)}

As shown in \eqref{eq:VP}, the computation of \(V_{\rm P}(\{\bm w_m, \bm v_n\})\) includes a Max operation and a Mean operation, and the same holds for \(V_{\rm S}(\{\bm w_m, \bm v_n\})\). As mentioned, the Max operation quantifies the worst-case QoS violation across users, while the Mean operation captures the average QoS violation. Table~\ref{tab:qos-aggregation} evaluates the effectiveness of these two operations under the four scenarios. As observed, the Max operation contributes more to feasibility before refinement, since it emphasizes the worst-case user whose QoS violation renders the whole solution infeasible. After refinement, Mean-only yields higher feasibility rates in Scenarios \#1 and \#2, while both operations achieve approximately $100\%$ in Scenarios \#3 and \#4. This is because the Mean operation penalizes deficits across all users, helping learn beam directions that better support QoS recovery through power reallocation. The combination of the two operations improves feasibility both before and after refinement by jointly addressing the worst-case and average QoS violations, with a more pronounced post-refinement gain in Scenario \#2.

\begin{table}[t]
\centering
\caption{Ablation Study: Penalty Terms \(V_{\rm P}(\{\bm w_m, \bm v_n\})\) and \(V_{\rm S}(\{\bm w_m, \bm v_n\})\).}
\label{tab:qos-aggregation}
\footnotesize
\setlength{\tabcolsep}{4pt}
\begin{tabular}{cccc}
\toprule
\multirow{2}{*}{Scen.} & \multirow{2}{*}{Term} & Feasibility Rate ($\%$)  & Feasibility Rate ($\%$)\\
& & (Before Refinement) & (After Refinement) \\
\toprule
& Max
& $68.17\pm0.31$ & $74.43\pm0.31$ \\
\#1& Mean
& $67.50\pm0.89$ & $74.60\pm0.30$ \\
& Max+Mean
& $68.43\pm0.42$ & $74.63\pm0.21$ \\
\midrule

& Max
& $34.53\pm3.39$ & $72.17\pm1.94$ \\
\#2& Mean
& $24.30\pm2.50$ & $74.30\pm0.50$ \\
& Max+Mean
& $39.53\pm0.99$ & $76.43\pm0.67$ \\
\midrule
& Max
& $99.67\pm0.25$ & $100.00\pm0.00$ \\
\#3& Mean
& $99.47\pm0.06$ & $100.00\pm0.00$ \\
& Max+Mean
& $99.73\pm0.25$ & $100.00\pm0.00$ \\
\midrule
& Max
& $92.13\pm3.33$ & $99.97\pm0.06$ \\
\#4& Mean
& $74.70\pm8.23$ & $99.97\pm0.06$ \\
& Max+Mean
& $92.67\pm2.44$ & $100.00\pm0.00$ \\
\bottomrule
\end{tabular}
\vspace{-0.3 cm}
\end{table}

\paragraph{Adaptive QoS Penalty Weight}
\label{subsec:qos-ablation}

\begin{table}[t]
\centering
\caption{Ablation Study: Adaptive QoS Penalty Weight.}
\label{tab:components}
\label{tab:edge-ablation}
\label{tab:loss-ablation}
\footnotesize
\setlength{\tabcolsep}{4pt}
\begin{adjustbox}{max width=\linewidth}
\begin{tabular}{ccccc}
\toprule
\multirow{2}{*}{Variant } & \multirow{2}{*}{Scen.} & Feasibility  & Sum rate & Inference\\
 &  & Rate ($\%$)  & (bits/s/Hz) & Time (ms)\\
\toprule
Sum-Rate  & \#1 & $32.03{\pm}26.03$ & $5.265{\pm}1.649$ & $8.169{\pm}0.003$\\
Only& \#2 & $0.13{\pm}0.15$ & $10.696{\pm}0.975$ & $8.436{\pm}0.006$\\\midrule
Fixed QoS  & \#1 & $74.10{\pm}0.20$ & $6.734{\pm}0.040$ & $8.156{\pm}0.008$\\
Penalty Weight& \#2 & $68.43{\pm}1.62$ & $14.802{\pm}0.099$ & $8.425{\pm}0.003$\\\midrule
Adaptive QoS  & \#1 & $74.63{\pm}0.21$ & $6.474{\pm}0.043$ & $8.475{\pm}0.003$\\
Penalty Weight& \#2 & $76.43{\pm}0.67$ & $14.520{\pm}0.029$ & $8.899{\pm}0.041$\\
\bottomrule
\end{tabular}
\end{adjustbox}
\vspace{-0.3 cm}
\end{table}

The loss function incorporates adaptive penalty weights \(\lambda_{\rm P}\) and \(\lambda_{\rm S}\), which are updated according to \eqref{eq:method-dual-update}. Alternatively, \(\lambda_{\rm P}\) and \(\lambda_{\rm S}\) can be fixed throughout training. Table~\ref{tab:loss-ablation} validates the effectiveness of adaptive QoS penalty weights. When the loss function contains only the sum-rate term with no QoS penalties, the feasibility rate remains very low. This indicates that the primary challenge lies in handling the QoS constraints for the considered problem. Adaptively updating the QoS penalty weights improves the feasibility rate in Scenarios \#1 and \#2. This is because adaptive weights adjust the penalty strength in response to QoS violations during training, helping balance sum-rate maximization and QoS satisfaction.

\subsubsection{QoS-Aware Refinement}
\label{subsec:rpr-ablation}

\begin{table}[t]
\centering
\caption{Ablation Study: QoS-Aware Refinement.}
\label{tab:rpr-ablation}
\footnotesize
\setlength{\tabcolsep}{4pt}
\begin{adjustbox}{max width=\linewidth}
\begin{tabular}{ccccc}
\toprule
\multirow{2}{*}{Scen. } & \multirow{2}{*}{Output} & Feasibility  & Sum rate & Inference\\
 &   & Rate ($\%$)  & (bits/s/Hz) & Time (ms)\\
\toprule
 & Unrefined & $68.43{\pm}0.42$ & $6.756{\pm}0.062$ & $5.989{\pm}0.011$\\
\#1 & Refined & $74.63{\pm}0.21$ & $5.750{\pm}0.014$ & $8.036{\pm}0.020$\\
 & Selected & $74.63{\pm}0.21$ & $6.474{\pm}0.043$ & $8.475{\pm}0.003$\\\midrule
 & Unrefined & $39.53{\pm}0.99$ & $17.349{\pm}0.059$ & $6.207{\pm}0.022$\\
\#2  & Refined & $76.43{\pm}0.67$ & $12.958{\pm}0.012$ & $8.266{\pm}0.019$\\
 & Selected & $76.43{\pm}0.67$ & $14.520{\pm}0.029$ & $8.899{\pm}0.041$\\\midrule
 & Unrefined & $99.73{\pm}0.25$ & $20.521{\pm}0.017$ & $6.022{\pm}0.007$\\
\#3  & Refined & $100.00{\pm}0.00$ & $13.758{\pm}0.006$ & $8.061{\pm}0.002$\\
 & Selected & $100.00{\pm}0.00$ & $20.487{\pm}0.016$ & $8.489{\pm}0.002$\\\midrule
 & Unrefined & $92.67{\pm}2.44$ & $33.347{\pm}0.101$ & $6.114{\pm}0.054$\\
\#4  & Refined & $100.00{\pm}0.00$ & $20.454{\pm}0.118$ & $8.124{\pm}0.005$\\
 & Selected & $100.00{\pm}0.00$ & $32.180{\pm}0.217$ & $8.676{\pm}0.014$\\
\bottomrule
\end{tabular}
\end{adjustbox}
\vspace{-0.3 cm}
\end{table}

We integrate a refinement module for power allocation in the test phase. Furthermore, a selection mechanism is adopted to choose the better solution between the unrefined and refined outputs. As observed, refinement improves feasibility across all four scenarios, especially for Scenario \#2, where the feasibility rises from \(39.53\%\) to \(76.43\%\). However, refined solutions may have lower sum rates, since the recomputed power allocation focuses on satisfying QoS constraints without directly maximizing the sum rate. Thanks to the selection mechanism, it prioritizes QoS-feasible solutions and retains the solution with the higher sum rate when both are feasible. Consequently, the selected solutions maintain a higher average sum rate than the purely refined counterparts. Besides, the refinement module introduces additional inference latency, which is on the order of the model’s inference time. Therefore, the refinement module can be deactivated when QoS requirements are easy to satisfy.

\subsection{Scalability Performance}

\label{subsec:user-count-transfer}
Table~\ref{tab:transfer} evaluates CRNet's scalability when extrapolating to larger numbers of PUs and/or SUs  across four scenarios without retraining or fine-tuning.
In Scenarios \#1 and \#2, growing SU/PU numbers substantially degrade the feasibility rate. For Scenario \#1 in particular, the system becomes infeasible when SU-PU pairs expand from \((1,2)\) to \((3,3)\) and \((3,4)\). This stems from limited degrees of freedom and stringent QoS requirements. In contrast, Scenarios \#3 and \#4 achieve considerably better feasibility due to abundant degrees of freedom, maintaining feasibility above \(95.47\%\). We also observe that CRNet’s achievable sum rate does not increase monotonically with user count. While the network architecture shares learnable weights over nodes and edges to accommodate varying problem sizes, learned relational patterns from small-scale problems may not perform as expected on large-scale instances.

\begin{table}[t]
\centering
\caption{Scalability with respect to the number of PUs and SUs.}
\label{tab:transfer}
\footnotesize
\setlength{\tabcolsep}{4pt}
\begin{adjustbox}{max width=\linewidth}
\begin{tabular}{ccccc}
\toprule
Scen. & {Train $\to$ Test} & Feasibility  & Sum rate & Inference\\
($N_{\rm S}, N_{\rm P}$) & ($N,M$)  & Rate ($\%$)  & (bits/s/Hz) & Time (ms)\\
\toprule
& $(1,2)\to(2,2)$ & $20.60{\pm}0.53$ & $5.407{\pm}0.100$ & $8.188{\pm}0.016$\\
{\#1} & {$(1,2)\to(2,3)$} & $1.40{\pm}0.35$ & $5.486{\pm}0.109$ & $8.242{\pm}0.016$\\
$(2,2)$ & {$(1,2)\to(3,3)$} & $0.00{\pm}0.00$ & N/A & $8.232{\pm}0.006$\\
 & {$(1,2)\to(3,4)$} & $0.00{\pm}0.00$ & N/A & $8.237{\pm}0.002$\\\midrule
  & $(4,6)\to(5,6)$ & $46.07{\pm}0.70$ & $13.532{\pm}0.109$ & $8.306{\pm}0.010$\\
{\#2} & $(4,6)\to(5,7)$ & $31.33{\pm}1.01$ & $13.861{\pm}0.113$ & $8.311{\pm}0.007$\\
$(8,8)$ & $(4,6)\to(6,7)$ & $9.60{\pm}0.60$ & $14.025{\pm}0.042$ & $8.332{\pm}0.014$\\
 & $(4,6)\to(6,8)$ & $4.60{\pm}0.00$ & $14.746{\pm}0.060$ & $8.379{\pm}0.027$\\ \midrule
 & $(1,3)\to(2,3)$ & $99.80{\pm}0.00$ & $25.304{\pm}0.537$ & $8.259{\pm}0.009$\\
{\#3} & $(1,3)\to(2,4)$ & $100.00{\pm}0.00$ & $23.335{\pm}0.361$ & $8.243{\pm}0.013$\\
$(16,7)$ & $(1,3)\to(3,4)$ & $99.67{\pm}0.31$ & $22.776{\pm}0.660$ & $8.260{\pm}0.008$\\
 & $(1,3)\to(3,5)$ & $99.13{\pm}0.42$ & $20.012{\pm}0.650$ & $8.273{\pm}0.005$\\\midrule
 & $(4,4)\to(5,4)$ & $99.80{\pm}0.00$ & $28.987{\pm}0.073$ & $8.334{\pm}0.007$\\
{\#4} & $(4,4)\to(5,5)$ & $99.47{\pm}0.12$ & $25.223{\pm}0.403$ & $8.321{\pm}0.008$\\
$(16,8)$ & $(4,4)\to(6,5)$ & $98.00{\pm}0.20$ & $21.982{\pm}0.113$ & $8.329{\pm}0.004$\\
 & $(4,4)\to(6,6)$ & $95.47{\pm}0.61$ & $19.672{\pm}0.348$ & $8.318{\pm}0.014$\\
\bottomrule
\end{tabular}
\end{adjustbox}
\vspace{-0.3 cm}
\end{table}


\section{Conclusion}
\label{sec:conclusion}
This paper investigated heterogeneous GNN-enabled beamforming design for QoS-constrained CSTNs. In particular, we modeled the CSTN system as a heterogeneous graph with two node types corresponding to PUs and SUs, which were characterized by distinct CSI attributes, alongside four inter-user interaction relations with manually defined edge features. The proposed CRNet was built upon node- and edge-aware TransformerConv layers and adopted structured beamforming generation to boost its expressiveness. During training, the loss function incorporated penalty terms with adjustable weights to balance the system objective and QoS constraints. Meanwhile, QoS-aware refinement was further introduced at the inference stage to strengthen QoS guarantees. Extensive experiments validated the efficacy of the proposed framework and demonstrated the merits of heterogeneous graph modeling, backbone architecture design, and the developed QoS-aware mechanisms, including structured beamforming generation, loss function design, and inference-stage refinement.

\bibliographystyle{IEEEtran}
\bibliography{
reference/gnn,
reference/physicsgenerator,
reference/qostraining,
reference/refinement,
reference/system
}

@IEEEtranBSTCTL{IEEEreferencecontrol,
  CTLuse_forced_etal       = {yes},
  CTLmax_names_forced_etal = {6},
  CTLnames_show_etal       = {1}
}

@inproceedings{kipf2017gcn,
  author    = {Kipf, Thomas N. and Welling, Max},
  title     = {Semi-Supervised Classification with Graph Convolutional Networks},
  booktitle = {International Conference on Learning Representations (ICLR)},
  year      = {2017}
}

@inproceedings{velickovic2018gat,
  author    = {Veli{\v{c}}kovi{\'c}, Petar and Cucurull, Guillem and Casanova, Arantxa and Romero, Adriana and Li{\`o}, Pietro and Bengio, Yoshua},
  title     = {Graph Attention Networks},
  booktitle = {International Conference on Learning Representations (ICLR)},
  year      = {2018}
}

@inproceedings{brody2022gatv2,
  author    = {Brody, Shaked and Alon, Uri and Yahav, Eran},
  title     = {How Attentive Are Graph Attention Networks?},
  booktitle = {International Conference on Learning Representations (ICLR)},
  year      = {2022}
}

@inproceedings{hu2020pretraining,
  author    = {Hu, Weihua and Liu, Bowen and Gomes, Joseph and Zitnik, Marinka and Liang, Percy and Pande, Vijay and Leskovec, Jure},
  title     = {Strategies for Pre-Training Graph Neural Networks},
  booktitle = {International Conference on Learning Representations (ICLR)},
  year      = {2020}
}

@inproceedings{shi2021unimp,
  author    = {Shi, Yunsheng and Huang, Zhengjie and Feng, Shikun and Zhong, Hui and Wang, Wenjing and Sun, Yu},
  title     = {Masked Label Prediction: Unified Message Passing Model for Semi-Supervised Classification},
  booktitle = {Proceedings of the Thirtieth International Joint Conference on Artificial Intelligence (IJCAI)},
  year      = {2021},
  pages     = {1548--1554},
  doi       = {10.24963/ijcai.2021/214}
}

@article{shen2021graph,
  author  = {Shen, Yifei and Shi, Yuanming and Zhang, Jun and Letaief, Khaled B.},
  title   = {Graph Neural Networks for Scalable Radio Resource Management: Architecture Design and Theoretical Analysis},
  journal = {IEEE J. Sel. Areas Commun.},
  year    = {2021},
  volume  = {39},
  number  = {1},
  pages   = {101--115},
  doi     = {10.1109/JSAC.2020.3036965}
}

@article{eisen2020optimal,
  author  = {Eisen, Mark and Ribeiro, Alejandro},
  title   = {Optimal Wireless Resource Allocation With Random Edge Graph Neural Networks},
  journal = {IEEE Trans. Signal Process.},
  year    = {2020},
  volume  = {68},
  pages   = {2977--2991},
  doi     = {10.1109/TSP.2020.2988255}
}

@article{li2024gnn,
  author  = {Li, Yuhang and Lu, Yang and Ai, Bo and Zhong, Zhangdui and Niyato, Dusit and Ding, Zhiguo},
  title   = {{GNN}-Enabled Max-Min Fair Beamforming},
  journal = {IEEE Trans. Veh. Technol.},
  year    = {2024},
  volume  = {73},
  number  = {8},
  pages   = {12184--12188},
  doi     = {10.1109/TVT.2024.3375020}
}

@article{li2025heterogeneous,
  author  = {Li, Yuhang and Lu, Yang and Zhang, Guangyang and Ai, Bo and Niyato, Dusit and Cui, Shuguang},
  title   = {Homogeneous and Heterogeneous Graph Learning for Hybrid Beamforming in {mmWave} Systems},
  journal = {IEEE Trans. Wireless Commun.},
  year    = {2025},
  volume  = {24},
  number  = {10},
  pages   = {8086--8100},
  doi     = {10.1109/TWC.2025.3564290}
}

@article{huang2024sub6ghz,
  author  = {Huang, Zhaohui and Wang, Zhaocheng and Chen, Sheng},
  title   = {Sub-6{GHz} Assisted {mmWave} Hybrid Beamforming With Heterogeneous Graph Neural Network},
  journal = {IEEE Trans. Commun.},
  year    = {2024},
  volume  = {72},
  number  = {11},
  pages   = {6917--6928},
  doi     = {10.1109/TCOMM.2024.3405372}
}

@article{mehrabian2024joint,
  author  = {Mehrabian, Ali and Wong, Vincent W. S.},
  title   = {Joint Spectrum, Precoding, and Phase Shifts Design for {RIS}-Aided Multiuser {MIMO} {THz} Systems},
  journal = {IEEE Trans. Commun.},
  year    = {2024},
  volume  = {72},
  number  = {8},
  pages   = {5087--5101},
  doi     = {10.1109/TCOMM.2024.3375816}
}

@article{zhao2025heterogeneous,
  author  = {Zhao, Jianyu and Yang, Chenyang and Liu, Tingting and Han, Shuangfeng and Wang, Xiaoyun},
  title   = {Designing Heterogeneous {GNN}s With Desired Permutation Properties for Wireless Resource Allocation},
  journal = {IEEE Open J. Commun. Soc.},
  year    = {2025},
  volume  = {6},
  pages   = {8049--8077},
  doi     = {10.1109/OJCOMS.2025.3612442}
}

@article{le2025starris,
  author  = {Le, Ha An and Van Chien, Trinh and Choi, Wan},
  title   = {Graph Neural Network-Based Active and Passive Beamforming for Distributed {STAR-RIS}-Assisted Multi-User {MISO} Systems},
  journal = {IEEE Trans. Commun.},
  year    = {2025},
  volume  = {73},
  number  = {10},
  pages   = {9299--9312},
  doi     = {10.1109/TCOMM.2025.3558504}
}

@inproceedings{wang2023edgegnn,
  author    = {Wang, Yunqi and Li, Yang and Shi, Qingjiang and Wu, Yik-Chung},
  title     = {Learning Cooperative Beamforming with Edge-Update Empowered Graph Neural Networks},
  booktitle = {ICC 2023 -- IEEE International Conference on Communications},
  year      = {2023},
  pages     = {5111--5116},
  doi       = {10.1109/ICC45041.2023.10278864}
}

@article{li2024crgat,
  author  = {Li, Yuhang and Lu, Yang and Ai, Bo and Dobre, Octavia A. and Ding, Zhiguo and Niyato, Dusit},
  title   = {{GNN}-Based Beamforming for Sum-Rate Maximization in {MU-MISO} Networks},
  journal = {IEEE Trans. Wireless Commun.},
  year    = {2024},
  volume  = {23},
  number  = {8},
  pages   = {9251--9264},
  doi     = {10.1109/TWC.2024.3361174}
}

@article{gu2024distributed,
  author  = {Gu, Yifan and She, Changyang and Bi, Suzhi and Quan, Zhi and Vucetic, Branka},
  title   = {Graph Neural Network for Distributed Beamforming and Power Control in Massive {URLLC} Networks},
  journal = {IEEE Trans. Wireless Commun.},
  year    = {2024},
  volume  = {23},
  number  = {8},
  pages   = {9099--9112},
  doi     = {10.1109/TWC.2024.3358903}
}

@article{liu2025multiris,
  author  = {Liu, Mengbing and Huang, Chongwen and Alhammadi, Ahmed and Di Renzo, Marco and Debbah, M{\'e}rouane and Yuen, Chau},
  title   = {Beamforming Design and Association Scheme for Multi-{RIS} Multi-User {mmWave} Systems Through Graph Neural Networks},
  journal = {IEEE Trans. Wireless Commun.},
  year    = {2025},
  volume  = {24},
  number  = {9},
  pages   = {7940--7954},
  doi     = {10.1109/TWC.2025.3563529}
}

@article{he2025icgnn,
  author  = {He, Changpeng and Lu, Yang and Ai, Bo and Dobre, Octavia A. and Ding, Zhiguo and Niyato, Dusit},
  title   = {{ICGNN}: Graph Neural Network Enabled Scalable Beamforming for {MISO} Interference Channels},
  journal = {IEEE Trans. Mobile Comput.},
  year    = {2025},
  volume  = {24},
  number  = {10},
  pages   = {10778--10791},
  doi     = {10.1109/TMC.2025.3570648}
}

@article{yin2026risgnn,
  author  = {Yin, Bo and Schampheleer, Jorn and Joseph, Wout and Deruyck, Margot},
  title   = {Graph Neural Network-Based Energy-Efficient Optimization for {RIS}-Assisted Wireless Networks},
  journal = {IEEE Trans. Wireless Commun.},
  year    = {2026},
  volume  = {25},
  pages   = {664--680},
  doi     = {10.1109/TWC.2025.3585772}
}

@article{chowdhury2024deep,
  author  = {Chowdhury, Arindam and Verma, Gunjan and Swami, Ananthram and Segarra, Santiago},
  title   = {Deep Graph Unfolding for Beamforming in {MU-MIMO} Interference Networks},
  journal = {IEEE Trans. Wireless Commun.},
  year    = {2024},
  volume  = {23},
  number  = {5},
  pages   = {4889--4903},
  doi     = {10.1109/TWC.2023.3323207}
}

@article{vanchien2024joint,
  author  = {Van Chien, Trinh and An Le, Ha and Hai Tung, Ta and Ngo, Hien Quoc and Chatzinotas, Symeon},
  title   = {Joint Power Allocation and User Scheduling in Integrated Satellite--Terrestrial Cell-Free Massive {MIMO} {IoT} Systems},
  journal = {IEEE Internet Things J.},
  year    = {2024},
  volume  = {11},
  number  = {20},
  pages   = {32883--32900},
  doi     = {10.1109/JIOT.2024.3423008}
}

@article{nguyen2019multi,
  author  = {Nguyen, Long D. and Tuan, Hoang Duong and Duong, Trung Q. and Poor, H. Vincent},
  title   = {Multi-User Regularized Zero-Forcing Beamforming},
  journal = {IEEE Trans. Signal Process.},
  year    = {2019},
  volume  = {67},
  number  = {11},
  pages   = {2839--2853},
  doi     = {10.1109/TSP.2019.2905833}
}

@article{shi2011iteratively,
  author  = {Shi, Qingjiang and Razaviyayn, Meisam and Luo, Zhi-Quan and He, Chen},
  title   = {An Iteratively Weighted {MMSE} Approach to Distributed Sum-Utility Maximization for a {MIMO} Interfering Broadcast Channel},
  journal = {IEEE Trans. Signal Process.},
  year    = {2011},
  volume  = {59},
  number  = {9},
  pages   = {4331--4340},
  doi     = {10.1109/TSP.2011.2147784}
}

@article{jin2024lowcomplexity,
  author  = {Jin, Weijie and Zhang, Jing and Wen, Chao-Kai and Jin, Shi and Li, Xiao and Han, Shuangfeng},
  title   = {Low-Complexity Joint Beamforming for {RIS}-Assisted {MU-MISO} Systems Based on Model-Driven Deep Learning},
  journal = {IEEE Trans. Wireless Commun.},
  year    = {2024},
  volume  = {23},
  number  = {7},
  pages   = {6968--6982},
  doi     = {10.1109/TWC.2023.3336742}
}

@article{liang2024data,
  author  = {Liang, Kai and Zheng, Gan and Li, Zan and Wong, Kai-Kit and Chae, Chan-Byoung},
  title   = {A Data and Model-Driven Deep Learning Approach to Robust Downlink Beamforming Optimization},
  journal = {IEEE J. Sel. Areas Commun.},
  year    = {2024},
  volume  = {42},
  number  = {11},
  pages   = {3278--3292},
  doi     = {10.1109/JSAC.2024.3431583}
}

@article{zhang2022model,
  author  = {Zhang, Juping and You, Minglei and Zheng, Gan and Krikidis, Ioannis and Zhao, Liqiang},
  title   = {Model-Driven Learning for Generic {MIMO} Downlink Beamforming With Uplink Channel Information},
  journal = {IEEE Trans. Wireless Commun.},
  year    = {2022},
  volume  = {21},
  number  = {4},
  pages   = {2368--2382},
  doi     = {10.1109/TWC.2021.3111843}
}

@article{xia2020model,
  author  = {Xia, Wenchao and Zheng, Gan and Wong, Kai-Kit and Zhu, Hongbo},
  title   = {Model-Driven Beamforming Neural Networks},
  journal = {IEEE Wireless Commun.},
  year    = {2020},
  volume  = {27},
  number  = {1},
  pages   = {68--75},
  doi     = {10.1109/MWC.001.1900239}
}

@article{xia2020deep,
  author  = {Xia, Wenchao and Zheng, Gan and Zhu, Yongxu and Zhang, Jun and Wang, Jiangzhou and Petropulu, Athina P.},
  title   = {A Deep Learning Framework for Optimization of {MISO} Downlink Beamforming},
  journal = {IEEE Trans. Commun.},
  year    = {2020},
  volume  = {68},
  number  = {3},
  pages   = {1866--1880},
  doi     = {10.1109/TCOMM.2019.2960361}
}

@article{chen2023qos,
  author  = {Chen, Guanghui and He, Shiwen and An, Zhenyu and Huang, Yongming and Yang, Luxi},
  title   = {A Deep Learning Method: {QoS}-Aware Joint {AP} Clustering and Beamforming Design for Cell-Free Networks},
  journal = {IEEE Trans. Commun.},
  year    = {2023},
  volume  = {71},
  number  = {12},
  pages   = {7023--7038},
  doi     = {10.1109/TCOMM.2023.3310537}
}

@article{li2024penaltydual,
  author  = {Li, Yang and Liu, Ya-Feng and Xu, Fan and Shi, Qingjiang and Chang, Tsung-Hui},
  title   = {Learning to Optimize {QoS}-Constrained Beamforming in Multi-User Systems: A Penalty-Dual Framework},
  journal = {IEEE Trans. Wireless Commun.},
  year    = {2024},
  volume  = {23},
  number  = {11},
  pages   = {16123--16138},
  doi     = {10.1109/TWC.2024.3437668}
}

@article{alizadeh2024qos,
  author  = {Alizadeh, Mehrazin and Mootoo, Xavier and Waqar, Omer and Tabassum, Hina},
  title   = {{QoS}-Aware Deep Unsupervised Learning for {STAR-RIS} Assisted Networks: A Novel Differentiable Projection Framework},
  journal = {IEEE Wireless Commun. Lett.},
  year    = {2024},
  volume  = {13},
  number  = {9},
  pages   = {2367--2371},
  doi     = {10.1109/LWC.2024.3413544}
}

@article{zhai2025power,
  author  = {Zhai, Yifan and Ma, Zhongjun and He, Bo and Xu, Wenhui and Li, Zhenxing and Wang, Jie and Miao, Hongyi and Gao, Aobo and Cao, Yewen},
  title   = {Joint Power Allocation Algorithm Based on Multi-Agent {DQN} in Cognitive Satellite--Terrestrial Mixed {6G} Networks},
  journal = {Mathematics},
  year    = {2025},
  volume  = {13},
  number  = {19},
  note    = {{Art. no. 3133}},
  doi     = {10.3390/math13193133}
}

@article{yates1995framework,
  author  = {Yates, Roy D.},
  title   = {A Framework for Uplink Power Control in Cellular Radio Systems},
  journal = {IEEE J. Sel. Areas Commun.},
  year    = {1995},
  volume  = {13},
  number  = {7},
  pages   = {1341--1347},
  doi     = {10.1109/49.414651}
}

@article{huang2026feasibility,
  author  = {Huang, Yunchuan and Kadan, Fehmi Emre and Dizdar, Onur and Wang, Stephen and Coon, Justin P.},
  title   = {Feasibility-Guided Beamforming for Cell-Free {ISAC}: A Graph Neural Deep-Unrolling Approach},
  journal = {IEEE Wireless Commun. Lett.},
  year    = {2026},
  volume  = {15},
  pages   = {3861--3865},
  doi     = {10.1109/LWC.2026.3707687}
}

@article{zhao2025learning,
  author  = {Zhao, Yifei and Zhou, Yong and Wang, Zixin and Shi, Yuanming and Cheng, Nan and Zhou, Haibo},
  title   = {Learning to Beamform for Integrated Sensing and Communication: A Graph Neural Network With Implicit Projection Approach},
  journal = {IEEE Trans. Wireless Commun.},
  year    = {2025},
  volume  = {24},
  number  = {7},
  pages   = {5931--5945},
  doi     = {10.1109/TWC.2025.3550315}
}

@article{alizadeh2023power,
  author  = {Alizadeh, Mehrazin and Tabassum, Hina},
  title   = {Power Control With {QoS} Guarantees: A Differentiable Projection-Based Unsupervised Learning Framework},
  journal = {IEEE Trans. Commun.},
  year    = {2023},
  volume  = {71},
  number  = {8},
  pages   = {4605--4619},
  doi     = {10.1109/TCOMM.2023.3282220}
}

@article{scutari2017sca,
  author  = {Scutari, Gesualdo and Facchinei, Francisco and Lampariello, Lorenzo},
  title   = {Parallel and Distributed Methods for Constrained Nonconvex Optimization---{Part I}: Theory},
  journal = {IEEE Trans. Signal Process.},
  volume  = {65},
  number  = {8},
  pages   = {1929--1944},
  year    = {2017},
  doi     = {10.1109/TSP.2016.2637317}
}

@ARTICLE{lin2018joint,
  author={Lin, Min and Lin, Zhi and Zhu, Wei-Ping and Wang, Jun-Bo},
  journal={IEEE J. Sel. Areas Commun.},
  title={Joint Beamforming for Secure Communication in Cognitive Satellite Terrestrial Networks}, 
  year={2018},
  volume={36},
  number={5},
  pages={1017--1029},
  doi={10.1109/JSAC.2018.2832819}}

@article{zheng2012physical,
  author  = {Zheng, Gan and Arapoglou, Pantelis-Daniel and Ottersten, Bj{\"o}rn},
  title   = {Physical Layer Security in Multibeam Satellite Systems},
  journal = {IEEE Trans. Wireless Commun.},
  year    = {2012},
  volume  = {11},
  number  = {2},
  pages   = {852--863},
  doi     = {10.1109/TWC.2011.120911.111460}
}

@article{lin2018robust,
  author  = {Lin, Zhi and Lin, Min and Wang, Jun-Bo and Huang, Yongming and Zhu, Wei-Ping},
  title   = {Robust Secure Beamforming for {5G} Cellular Networks Coexisting With Satellite Networks},
  journal = {IEEE J. Sel. Areas Commun.},
  year    = {2018},
  volume  = {36},
  number  = {4},
  pages   = {932--945},
  doi     = {10.1109/JSAC.2018.2824760}
}

@techreport{3gpp38901,
  author      = {{3GPP}},
  title       = {Study on Channel Model for Frequencies from 0.5 to 100 {GHz}},
  institution = {3rd Generation Partnership Project},
  type        = {TR},
  number      = {38.901 V14.3.0},
  month       = dec,
  year        = {2017}
}

@article{fontanesi2026ai,
  author  = {Fontanesi, Gianluca and Ort{\'i}z, Flor and Lagunas, Eva and Garc{\'e}s-Socarr{\'a}s, Luis Manuel and Monzon Baeza, Victor and V{\'a}zquez, Miguel {\'A}ngel and V{\'a}squez-Peralvo, Juan Andr{\'e}s and Minardi, Mario and Vu, Ha Nguyen and Honnaiah, Puneeth Jubba and Lacoste, Clement and Drif, Youssouf and Marrero, Liz Martinez and Daoud, Saed and Abdu, Tedros Salih and Eappen, Geoffrey and Rehman, Junaid Ur and Martins, Wallace Alves and Henarejos, Pol and Al-Hraishawi, Hayder and Merlano Duncan, Juan Carlos and Vu, Thang X. and Chatzinotas, Symeon},
  title   = {Artificial Intelligence for Satellite Communication: A Survey},
  journal = {IEEE Commun. Surveys Tuts.},
  year    = {2026},
  volume  = {28},
  pages   = {1381--1435},
  doi     = {10.1109/COMST.2025.3534617}
}

@article{zhang2020multicast,
  author  = {Zhang, Hongming and Jiang, Chunxiao and Wang, Jingjing and Wang, Li and Ren, Yong and Hanzo, Lajos},
  title   = {Multicast Beamforming Optimization in Cloud-Based Heterogeneous Terrestrial and Satellite Networks},
  journal = {IEEE Trans. Veh. Technol.},
  volume  = {69},
  number  = {2},
  pages   = {1766--1776},
  year    = {2020},
  doi     = {10.1109/TVT.2019.2959933}
}
\end{document}